\pdfoutput=1
\documentclass[aps,prd,twocolumn,superscriptaddress,nofootinbib,floatfix,preprintnumbers]{revtex4-2}
\usepackage{amsmath,amssymb}
\usepackage{slashed}
\usepackage{graphicx}
\usepackage{xcolor}
\usepackage[colorlinks=true,allcolors=blue!50!black]{hyperref}
\graphicspath{{figs/}}
\usepackage{booktabs}

\begin{document}

\title{The pion decay constant
in the two-flavor Schwinger model\\  from matrix product states}

\author{Jo\~{a}o Barata}
\affiliation{Physics Division, Brookhaven National Laboratory, Upton, NY 11973, USA}

\author{Andreas J\"{u}ttner}
\affiliation{European Organization for Nuclear Research (CERN),  Theoretical Physics Department, CH-1211 Geneva, Switzerland}
\affiliation{School of Physics and Astronomy, University of Southampton, Southampton SO17 1BJ, UK}

\author{Joseph Moscoso}
\affiliation{Department of Physics, University of Maryland, College Park, MD 20742, USA}
\affiliation{Department of Physics and Astronomy, University of North Carolina, Chapel Hill, North Carolina 27516-3255, USA}
\affiliation{Nuclear Science Division, Lawrence Berkeley National Laboratory, Berkeley, California 94720, USA}

\author{Enrique Rico}
\affiliation{European Organization for Nuclear Research (CERN),  Theoretical Physics Department, CH-1211 Geneva, Switzerland}
\affiliation{EHU Quantum Center and Department of Physical Chemistry, University of the Basque Country UPV/EHU, P.O. Box 644, 48080 Bilbao, Spain}
\affiliation{DIPC - Donostia International Physics Center, Paseo Manuel de Lardizabal 4, 20018 San Sebasti\'{a}n, Spain}
\affiliation{IKERBASQUE, Basque Foundation for Science, Plaza Euskadi 5, 48009 Bilbao, Spain}

\date{\today}
\preprint{CERN-TH-2026-254}

\begin{abstract}
We present a determination of the pion decay constant in the two-flavor Schwinger model using matrix product states. We compute the vacuum-to-pion axial-current matrix element directly, with a systematic uncertainty budget accounting for finite bond dimension, finite volume, lattice spacing, and the chiral extrapolation. We obtain the chiral-limit value $F_\pi=0.3991(41)$ with approximately $1\%$ precision, consistent with the sine-Gordon prediction and the current algebra bound $F_\pi\leq1/\sqrt{2\pi}$. The pion mass and renormalized condensate also reproduce analytic predictions. By contrast, the Gell-Mann--Oakes--Renner ratio yields $F_{\rm GMOR}=0.447(20)$. Spectral sum rules explain this difference through contributions from states other than the pion, which remain relevant in the chiral limit. Our results demonstrate controlled, percent-level Hamiltonian calculations of hadronic matrix elements and provide benchmarks for future quantum simulations.

\end{abstract}

\maketitle

\section{Introduction}
\label{sec:intro}
Hadronic matrix elements (HMEs) connect QCD to experimentally measured
hadronic observables~\cite{Gattringer:2010zz,FlavourLatticeAveragingGroupFLAG:2024oxs}. They encode the coupling of hadrons to external
probes and provide nonperturbative input for precision tests of the
Standard Model. Euclidean lattice QCD offers a systematically improvable
framework for determining many of these quantities~\cite{FlavourLatticeAveragingGroupFLAG:2024oxs}.
Nonetheless, observables defined through real-time correlations or light-like
separations are more challenging, requiring indirect strategies based
on effective theory methods~\cite{Cichy:2018mum,Ji:2013dva} or the reconstruction of
spectral information~\cite{Hansen:2017mnd,Hansen:2019idp}.

Among the simplest HMEs in QCD are those describing the coupling of
a current to single-hadron states. For instance, the vacuum-to-pion axial-current
matrix element defines the pion decay constant, a basic parameter of
low-energy chiral dynamics~\cite{Gasser:1983yg}, and simulations of lattice-QCD are nowadays capable of computing it at very high precision~\cite{FlavourLatticeAveragingGroupFLAG:2024oxs}.
However, as pointed out by Maiani and Testa~\cite{Maiani:1990ca}, two-pion matrix elements, which probe final-state interactions and resonances, are accessible only indirectly from  Euclidean correlators:
the finite-volume states are interacting, and relating their energies and
current matrix elements  to infinite-volume scattering
amplitudes requires extra steps~\cite{Luscher:1990ux,Lellouch:2000pv,Meyer:2011um}. A direct treatment of these states and their real-time evolution
would therefore provide a complementary route to this information, extending our ability to study
the structure and dynamics of hadronic matter.

The Hamiltonian formulation of lattice gauge theories provides such a
setting. Matrix elements can be evaluated between
the Hamiltonian's eigenstates,
and correlations at timelike separations
can be accessed through real-time
evolution~\cite{Banuls:2019bmf,Bauer:2022hpo}. The practical realization of such a program has been advanced by recent developments in
quantum information science (QIS), including the formulation and implementation of lattice gauge theories on quantum platforms~\cite{Banuls:2019bmf,Bauer:2022hpo,Barata:2026gee} and quantum-inspired classical methods, such as tensor networks~\cite{Banuls:2019rao,DellaMorte:2026pmm,Davoudi:2026otw}. Using these methods to study HMEs, see e.g.~\cite{Farrell:2022vyh,Banuls:2025wiq} for recent examples, requires several crucial ingredients:
reliable preparation of the interacting vacuum and hadronic states on the lattice,
correctly normalized transition operators, and controlled
infinite-volume and continuum extrapolations. Despite progress in these directions in lower-dimensional gauge theories, see e.g.~\cite{Banuls:2013jaa,Itou:2023img,Barata:2024bzk,Barata:2025jhd,Ikeda:2025bjb,Farrell:2023fgd,Kreshchuk:2020aiq,Lamm:2019uyc,PhysRevD.104.014512,Banuls:2025wiq,Chen:2025zeh,Farrell:2022vyh,Chernyshev:2025lil}, precision determinations of HMEs remain comparatively less developed than studies of spectra and dynamics using QIS methods~\cite{Banuls:2019bmf,Banuls:2019rao,Bauer:2022hpo}.

In this work we initiate a program of precision calculations of low-energy hadronic matrix
elements in $(1+1)$-dimensional gauge theories, beginning with the pion
decay constant \textit{analog}\footnote{In the remainder of this work we refer to this quantity simply as the pion decay constant. However, one should bear in mind that its interpretation differs from that in QCD: the Mermin--Wagner--Coleman theorem~\cite{Coleman:1973ci,Mermin:1966fe} forbids spontaneous breaking of continuous chiral symmetry in two spacetime dimensions. Nevertheless, states analogous to QCD pions exist, and a pion decay constant can be defined through the vacuum-to-pion axial-current matrix element.} in the two-flavor Schwinger
model~\cite{Schwinger:1962tp}. This theory describes quantum
electrodynamics in one spatial dimension with two flavors of
fundamental fermions. It admits a dual bosonic description whose light
sector becomes gapless as the fermion mass vanishes, while a gapped mode carries the axial anomaly~\cite{Coleman:1976uz,Gattringer:1993ec}.
At nonzero fermion mass, the light sector supports an isotriplet of pion-like states, allowing us to study masses, decay
constants, and form factors in analogy to QCD. Moreover, exact low-energy results are available analytically~\cite{Zamolodchikov:1995xk,Lukyanov:1996jj,Smilga:1996pi}, allowing direct tests of numerical determinations that are generally unavailable in QCD and providing a valuable benchmark for QIS methods.

Using matrix product states implemented in the tensor network package \texttt{ITensor}~\cite{Fishman:2020gel}, we determine the pion mass, the renormalized condensate, and the vacuum-to-pion matrix element $\langle 0 | A^\mu | \pi \rangle$ for 88 combinations of lattice spacing, lattice size, and quark mass. We take the infinite-bond-dimension, infinite-volume, continuum, and chiral limits in sequence, estimating the uncertainty associated with each extrapolation. The extracted mass and chiral condensate reproduce analytical expectations, while the current matrix element yields a pion decay constant $F_\pi=0.3991(41)$, with a relative uncertainty of approximately $1\%$. The Gell-Mann--Oakes--Renner (GMOR) ratio evaluated on the same ensembles and extrapolated to the chiral limit gives $F_{\mathrm{GMOR}}=0.447(20)$, consistent with theoretical expectations. Spectral sum rules explain why these two determinations differ: current algebra bounds the pion decay constant by $F_\pi \leq 1/\sqrt{2\pi}=0.39894$, whereas the GMOR ratio also includes contributions from states other than the pion and therefore need not equal $F_\pi$. Our results demonstrate a controlled, percent level determination of a hadronic matrix element in the Hamiltonian formulation and provide reference values for future quantum simulations. At the same time, we can compare our results for the decay constant to light-cone~\cite{Harada:1993va} and Euclidean-space lattice calculations~\cite{Castellanos:2023rdw,Albandea:2025dhu}.

The paper is organized as follows. Sections~\ref{sec:model}
and~\ref{sec:sumrules} describe the continuum model, its predictions,
and the spectral sum rules. Sections~\ref{sec:lattice}
and~\ref{sec:analysis} present the lattice formulation and uncertainty
analysis. Results are given in Sec.~\ref{sec:results} and compared with
Monte Carlo determinations in Sec.~\ref{sec:comparison}.
Section~\ref{sec:conclusions} contains our conclusions.

\section{The two-flavor Schwinger model}
\label{sec:model}

The Schwinger model is defined in terms of two fundamental fermionic fields $\psi_{1,2}$ and a U(1) gauge field $A^\mu$, following the Lagrangian density
\begin{equation}
  \mathcal{L} = -\frac{1}{4} F_{\mu\nu} F^{\mu\nu}
  + \sum_{f=1,2} \bar\psi_f \left( i \gamma^\mu D_\mu - m_q \right) \psi_f ,
  \label{eq:lagrangian}
\end{equation}
with $D_\mu = \partial_\mu + i g A_\mu$ and a common fermion mass $m_q$. The coupling $g$ has the dimension of mass,
and we set $g = 1$ throughout, while we quote all necessary quantities in units of $g$.

Each flavor current bosonizes as
$\bar\psi_f \gamma^\mu \psi_f = \pi^{-1/2} \epsilon^{\mu\nu} \partial_\nu
\varphi_f$, in terms of a canonically normalized scalar
$\varphi_f$~\cite{Coleman:1976uz}. The flavor-singlet combination
$\varphi_+ = (\varphi_1 + \varphi_2)/\sqrt{2}$ couples to the gauge field and
acquires the mass $\mu^2 = 2 g^2/\pi$, while the isotriplet combination
$\varphi_3 = (\varphi_1 - \varphi_2)/\sqrt{2}$ remains massless at
$m_q = 0$. For $m_q \ll g$ the singlet sector decouples and the low-energy dynamics
of $\varphi_3$ is that of a sine-Gordon model with $\beta^2 = 2\pi$ and a
coupling proportional to $m_q$, and the states organize in terms of a pion isotriplet and a heavier state~\cite{Coleman:1976uz}
\begin{align}\label{eq:msigma eq sqrt3 Mpi}
 m_\sigma = \sqrt{3} m_\pi\,.
\end{align}
This exact solution fixes the mass dependence of the
pion mass and of the condensate~\cite{Zamolodchikov:1995xk,Lukyanov:1996jj,
Smilga:1996pi,Albandea:2025dhu},
\begin{align}
 m_\pi &= A\, m_q^{2/3} g^{1/3} , & A &= 2.0083\ldots ,
  \label{eq:asg} \\
  \Sigma \equiv \langle \bar u u + \bar d d \rangle &= -c\, m_q^{1/3} g^{2/3} ,
  & c &= 0.7762\ldots \,.
  \label{eq:csg}
\end{align}
The
condensate vanishes as $m_q \to 0$, as it must in two
dimensions~\cite{Coleman:1973ci}. The nonanalytic powers of $m_q$ reflect the
scaling dimension of the mass operator in the massless
theory~\cite{Affleck:1985wa,Smilga:1995qf}.

The equal-masses theory is invariant under the vector
isospin rotations SU(2)$_V$, generated by the charges of
\begin{align}
    V^a_\mu = \bar\psi\gamma_\mu(\tau^a/2)\psi,
\end{align}
where under parity,
$\psi(t, x) \to \gamma^0\psi(t, -x)$.
Charge conjugation and the isospin rotation by $\pi$ about the $y$ axis
combine into $G$-parity, $G = C\, e^{i\pi J_y}$,
which commutes with isospin, so that all members of a multiplet share its eigenvalue~\cite{Itou:2023img}. We classify the
light mesons in the theory by $J^{PG}$, with $J$ the isospin, through their interpolating
operators,
\begin{equation}
  \begin{aligned}
    \pi_a &= -i\bar\psi\gamma^5\tau_a\psi , & J^{PG} &= 1^{-+} , \\
    \sigma &= \bar\psi\psi , & J^{PG} &= 0^{++} , \\
    \eta &= -i\bar\psi\gamma^5\psi , & J^{PG} &= 0^{--} .
  \end{aligned}
  \label{eq:mesons}
\end{equation}
As the vector currents are
odd under $C$, so are the bosons, $\varphi_f \to -\varphi_f$, while
$e^{i\pi J_y}$ exchanges the two flavor currents and hence
$\varphi_1 \leftrightarrow \varphi_2$. Thus $\varphi_3$ is $G$-even and
$\varphi_+$ is $G$-odd. The pion is $G$-even, unlike in four dimensions; this distinction is relevant as we
discuss below.

The bosonization dictionary further determines the properties of the isovector axial current
$A^{3\mu} = \bar\psi \gamma^\mu \gamma^5 (\tau^3/2) \psi$:
\begin{align}\label{eq:abos}
  A^{3\mu} = \frac{1}{2}\left( A_1^\mu - A_2^\mu \right)
  &= \frac{1}{2\sqrt{\pi}} \partial^\mu (\varphi_1 - \varphi_2)\\ \notag
  &= \frac{1}{\sqrt{2\pi}}\, \partial^\mu \varphi_3 ,
\end{align}
where the factor $1/2$ comes from the generator and the $\sqrt{2}$ from the
normalization of $\varphi_3$. We define the dimensionless decay constant from the relation
\begin{equation}
  \langle 0 | A^{3\mu}(0) | \pi(p) \rangle = i p^\mu F_\pi .
  \label{eq:fpidef}
\end{equation}
If the pion is created by $\varphi_3$ with unit amplitude, Eq.~\eqref{eq:abos} implies
\begin{equation}
  F_\pi = \frac{1}{\sqrt{2\pi}}\, ,
  \label{eq:fwv}
\end{equation}
in the chiral limit,
which coincides with the value predicted by the Witten--Veneziano
relation~\cite{Witten:1979vv,Veneziano:1979ec,Gattringer:1993ec,
Castellanos:2023rdw}. The value
$F_\pi = 3^{-3/4} \approx 0.4387$ follows instead from inserting
Eqs.~\eqref{eq:asg} and~\eqref{eq:csg} into the GMOR
relation~\cite{Albandea:2025dhu}, $F_\pi^2 m_\pi^2 = -m_q \Sigma$, since
$c/A^2 = 3^{-3/2}$ exactly. The next section examines what distinguishes these two results.

\section{Ward identities and spectral sum rules}
\label{sec:sumrules}
The spectral function of the isovector current is constrained by both the
current algebra and the axial Ward identity.
Let $\rho(s)$ be the spectral density of the isovector current, defined
through its K\"all\'en--Lehmann representation~\cite{Weinberg:1995mt}
\begin{multline}
  \sum_n (2\pi)^2 \delta^{(2)}(p - p_n)\,
  \langle 0 | A^3_\mu(0) | n \rangle \langle n | A^3_\nu(0) | 0 \rangle \\
  = 2\pi\, \theta(p^0)\, p_\mu p_\nu\, \rho(p^2) .
  \label{eq:spectral}
\end{multline}
In two dimensions $\gamma^\mu \gamma^5 = \epsilon^{\mu\nu}\gamma_\nu$, so the
axial and vector isovector currents are dual, $A^{3\mu} = \epsilon^{\mu\nu}
V^3_\nu$~\cite{Abdalla:1991vua}, and a single distribution $\rho$ describes both. With
relativistically normalized states the pion contributes
$F_\pi^2\, \delta(s - m_\pi^2)$, see Appendix~\ref{app:checks}, and we can write
\begin{equation}
  \rho(s) = F_\pi^2\, \delta(s - m_\pi^2) + \rho_c(s) ,
  \label{eq:rhosplit}
\end{equation}
where $\rho_c$ collects all other states and, each term of
Eq.~\eqref{eq:spectral} being a squared modulus, $\rho_c(s) \ge 0$.

Two sum rules determine the integrals $\int ds\,\rho(s)$ and
$\int ds\,s\,\rho(s)$. We denote the contributions from states other
than the pion by
\begin{equation}
  W_0 = \int ds\, \rho_c(s) , \qquad W_1 = \int ds\, s\, \rho_c(s) .
  \label{eq:w0w1}
\end{equation}
By Eq.~\eqref{eq:abos}, the current is proportional to the gradient
of the canonically normalized field $\varphi_3$. Their spectral
functions are therefore related by
$\rho(s)=\rho_\varphi(s)/(2\pi)$.
In the full theory, the field obeys
\begin{equation}
  [\varphi_3(t,x),\,\partial_t\varphi_3(t,y)] = i\,\delta(x-y),
\end{equation}
which fixes $\int ds\,\rho_\varphi(s)=1$ and hence
$\int ds\,\rho(s)=1/(2\pi)$.
Writing the
pion's share of $\rho_\varphi$ as $Z\,\delta(s - m_\pi^2)$, with $0 \le Z
\le 1$ the usual weight of a one-particle pole (Sec.~10.7 of
Ref.~\cite{Weinberg:1995mt}; Sec.~7.1 of Ref.~\cite{Peskin:1995ev}), the first sum rule leads to
\begin{equation}
  F_\pi^2 + W_0 = \frac{1}{2\pi} ,
  \label{eq:sr0}
\end{equation}
or, separating the pion contribution
\begin{equation}
  F_\pi^2 = \frac{Z}{2\pi} , \qquad W_0 = \frac{1 - Z}{2\pi} .
  \label{eq:zform}
\end{equation}
Since $W_0 \ge 0$, Eq.~\eqref{eq:sr0} ensures
\begin{align}\label{eq:Fpi bound}
F_\pi \le 1/\sqrt{2\pi}\,.
\end{align}
Eq.~\eqref{eq:fwv} corresponds to the case $Z = 1$, in which $\varphi_3$ creates only the pion.
In the chiral limit $Z$ is known exactly~\cite{Karowski:1978vz,Babujian:1998uw}:
\begin{equation}
  Z = (1 + \xi)\,\frac{\pi\xi/2}{\sin(\pi\xi/2)}\,
  \exp\!\left[-\frac{1}{\pi}\int_0^{\pi\xi} \frac{t\,dt}{\sin t}\right]
  = 0.9787 ,
  \label{eq:zsg}
\end{equation}
where we used $\xi = \beta^2/(8\pi - \beta^2) =1/3$. The pion state therefore carries $97.9\%$ of the first sum rule,
and the chiral limit of the decay constant is

\begin{equation}
  F_\pi(m_q \to 0) = \sqrt{Z/2\pi}\;  = 0.3947\,
  \label{eq:fpizsg}
\end{equation}
$1.1\%$ below the bound of Eq.~\eqref{eq:fwv}, which the pion
nearly but not exactly saturates. A light-cone calculation at strong coupling
found $F_\pi=0.3945$~\cite{Harada:1993va}, see Sec.~\ref{sec:comparison}.

The explicit breaking of chiral
symmetry
\begin{equation}
  \partial_\mu A^{3\mu} = 2 m_q\, P^3, \qquad
  P^3 = \bar\psi\, i\gamma^5 \tfrac{\tau^3}{2}\, \psi ,
  \label{eq:divA}
\end{equation}
further fixes the properties of the spectral function.
Contracting Eq.~\eqref{eq:spectral} with $p^\mu
p^\nu$ gives the pseudoscalar spectral function in terms of $\rho$,
\begin{equation}
  \rho_P(s) = \frac{s^2\, \rho(s)}{4 m_q^2} .
  \label{eq:rhoP}
\end{equation}
Integrating the axial Ward identity
\begin{align}
    i\partial_\mu\langle A_\mu^3(x) P^3(0)\rangle=2m_q\langle P^3(x)P^3(0)\rangle+\frac{\Sigma}2\delta^{(2)}(x)\,,
\end{align}
relates the pseudoscalar susceptibility
\begin{equation}
\begin{split}
  \chi_P \equiv \int d^2x\, \langle P^3(x) P^3(0) \rangle
  &= \int ds\, \frac{\rho_P(s)}{s}
   \,,
\end{split}
  \label{eq:chiP}
\end{equation}
to the condensate
\begin{align}
    4 m_q^2\, \chi_P &= -m_q \Sigma\,.
\end{align}
Combining this with Eqs.~\eqref{eq:rhosplit} and~\eqref{eq:w0w1} the second sum rule reads
\begin{equation}
  F_\pi^2\, m_\pi^2 + W_1 = -m_q \Sigma \equiv F_{\rm GMOR}^2\, m_\pi^2 \, ,
  \label{eq:sr1}
\end{equation}
where the second equality defines the GMOR ratio.
Unlike the first sum rule, Eq.~\eqref{eq:sr1} contains an ultraviolet divergence associated with the condensate. Both sides must therefore be renormalized using the same prescription.
On the lattice Eq.~\eqref{eq:sr1} holds with
$m_{\rm lat}$ in place of $m_q$, an $O(a)$ mismatch, and we shall consider both sum rules in the chiral limit.

The GMOR relation $F_\pi^2 m_\pi^2 = -m_q\Sigma$ corresponds to Eq.~\eqref{eq:sr1} with
$W_1 = 0$. In four dimensions this relation is exact at leading order in $m_q$: the
states other than the pion have masses of order $\Lambda$ and couple to
$\partial_\mu A^\mu$ with amplitude $\propto m_q$, so by Eq.~\eqref{eq:rhoP}
$F_\pi^2 m_\pi^2 = O(m_q)$ while $W_1 =
O(m_q^2)$~\cite{Gasser:1983yg,Scherer:2002tk}. In the two-flavor
Schwinger model the low-energy theory has one scale, $m_\pi \propto
m_q^{2/3}$, and every state
has a mass proportional to it.
Both terms of Eq.~\eqref{eq:sr1} then scale as $m_q^{4/3}$, and
$W_1/m_\pi^2$ tends to a constant.
The
leading order GMOR relation discussed in~\cite{Albandea:2025dhu} corresponds to $W_1/m_\pi^2 \to
0$, which with Eqs.~\eqref{eq:asg} and~\eqref{eq:csg} gives $F_{\rm GMOR}
\to (c/A^2)^{1/2} = 3^{-3/4} = 0.4387$. This exceeds the bound of
Eq.~\eqref{eq:Fpi bound}, so the pion can not saturate both sum rules at once:
Eqs.~\eqref{eq:asg}, \eqref{eq:csg} and~\eqref{eq:sr0} imply, in the chiral
limit,
\begin{equation}
  \frac{W_1}{m_\pi^2} = F_{\rm GMOR}^2 - F_\pi^2 \;\ge\; 3^{-3/2} -
  \frac{1}{2\pi} = 0.0333 ,
  \label{eq:w1bound}
\end{equation}
i.e.\ the states other than the pion carry at least $1-F_\pi^2/F_{\rm GMOR}^2\approx 17.3\%$ of the second
sum rule.

\section{Lattice formulation}
\label{sec:lattice}

We discretize the two-flavor Schwinger model using the Kogut--Susskind
staggered formulation~\cite{Kogut:1974ag,Susskind:1976jm} on $N$ sites
per flavor with lattice spacing $a$ and open boundaries. Working in
temporal gauge and eliminating the gauge field through Gauss's law
with a vanishing background field~\cite{Hamer:1997dx,Byrnes:2002nv,
Banuls:2013jaa,Okuda:2022hsq}, the Hamiltonian reads
\begin{align}
  H &= -\frac{i}{2a} \sum_{f} \sum_{n=1}^{N-1}
       \left( c^\dagger_{n,f} c_{n+1,f} - \mathrm{h.c.} \right)
     \nonumber \\
    &\quad + m_{\rm lat} \sum_{f} \sum_{n=1}^{N} (-1)^n\, c^\dagger_{n,f} c_{n,f}
     + \frac{g^2 a}{2} \sum_{n=1}^{N-1} L_n^2 ,
  \label{eq:ham}
\end{align}
where the electric field on the link between sites $n$ and $n+1$ is fixed by Gauss's law,

\begin{equation}
  L_n = \sum_{k=1}^{n} \sum_f \left[ c^\dagger_{k,f} c_{k,f}
        - \tfrac12\left(1 - (-1)^k\right) \right] ,
  \nonumber
\end{equation}
and the model is mapped onto a chain of $2N$ spins by a Jordan--Wigner
transformation~\cite{Jordan:1928wi}. The continuum limit is taken as
$a \to 0$ at fixed $g$, with $g=1$ in our units. We use the improved
lattice mass
\begin{align}\label{eq:shift}
    m_{\rm lat} = m_q - a g^2/4 \, ,
\end{align}
dictated by discrete chiral
symmetry~\cite{Dempsey:2022nys,Dempsey:2023gib}, and quote $m_q$ throughout.

\subsection{Symmetries and quantum numbers}
\label{sec:symm_lat}

Following~\cite{Itou:2023img}, the isospin generators on the lattice are
\begin{gather}
  J_z = \frac12 \sum_{n=1}^{N} \bigl( c^\dagger_{n,1} c_{n,1}
        - c^\dagger_{n,2} c_{n,2} \bigr) ,
  \label{eq:jz} \\
  J_+  = \sum_{n=1}^{N} c^\dagger_{n,1} c_{n,2} = J_-^\dagger \, , \notag \\
  \mathbf{J}^2 = \tfrac12 \left( J_+ J_- + J_- J_+ \right) + J_z^2 \, .
  \label{eq:j2}
\end{gather}
The hopping and mass terms of Eq.~\eqref{eq:ham} are diagonal in flavor
and identical for both flavors, while the electric field depends only
on the total charge. All three generators therefore commute with $H$.
In particular, $J_z$ is half the difference of the
two flavor numbers, each conserved separately. On the spin chain the
two flavors of a site are neighbors, so $J_\pm$ are products of
neighboring raising and lowering operators. We evaluate
$\langle\mathbf{J}^2\rangle$ on every converged state. All states
identified as pions satisfy
$|\langle\mathbf{J}^2\rangle - 2| < 1\times10^{-5}$, while the vacuum
has $\mathbf{J}^2=0$.

The flavor exchange $F$, $c_{n,1} \leftrightarrow c_{n,2}$, normalized so
that $F|\Omega\rangle = |\Omega\rangle$, is the isospin rotation
$e^{i\pi J_x}$ up to a constant phase at fixed fermion number. It commutes
with $H$, equals $+1$ on an isosinglet, and has eigenvalues $\{+1,-1,-1\}$
on an isotriplet, with $F|\pi^0\rangle=-|\pi^0\rangle$.

Parity and charge conjugation exchange the even and odd sublattices
and involve a one-site translation~\cite{Banuls:2013jaa,Itou:2023img}.
With open boundaries, neither operator commutes with $H$, but the
phase or sign of its expectation value can still serve as an
approximate label~\cite{Banuls:2013jaa,Itou:2023img}.

We label isosinglets by parity and $G$-parity, using the operators $P$
and $C$ defined in~\cite{Itou:2023img} and constructing $G$ by combining
$C$ with flavor exchange. For each state, we normalize the expectation
values of $P$ and $G$ by their respective vacuum expectation values.
We identify the isosinglet sector through $\mathbf{J}^2=0$ and the
scalar channel through its overlap with the staggered scalar density,
\begin{equation}
    O_S = \sum_n \sum_f (-1)^n c^\dagger_{n,f} c_{n,f},
\end{equation}
which carries the quantum numbers of $\sigma$ in Eq.~\eqref{eq:mesons}.
Its matrix element between the vacuum and any pion state vanishes.

\subsection{Simulation parameters}
\label{sec:params}

The main parameter set, listed in Table~\ref{tab:grid}, contains 88 ensembles
at seven lattice spacings between $ag=0.4$ and $0.83$, four lattice sizes
$N=30$--$60$, and five quark masses. We analyze the decay constant
at $m_q/g=0.05$, $0.1$, and $0.2$.
As discussed below, for $m_q/g=0.4$, the
orthogonality penalty does not raise the vacuum above the pion
triplet, so the excited-state search returns the vacuum.
We therefore exclude this mass from the decay-constant analysis,
but retain its condensate, which is computed directly from the
ground state.
We obtain the ground and excited states using the density matrix
renormalization group (DMRG)~\cite{White:1992zz,White:1993zza}, with a
truncation cutoff of $10^{-12}$ and a maximum bond dimension $D$.
We compute each ensemble at several bond dimensions to check convergence.
We retain $F_\pi$ only for $D\ge300$ and when increasing $D$ from the
previous value changes $F_\pi$ by less than $0.3\%$. Most results use
$D=600$, with the remainder at $D=300$--$5000$.
\subsection{States}
\label{sec:states}
Excited states are found sequentially by minimizing the energy with
an overlap penalty that enforces orthogonality to previously
converged states. The lowest pion triplet comprises the three lowest
states with $\langle\mathbf{J}^2\rangle\simeq2$. Diagonalizing $J_z$
within this subspace gives an orthonormal basis
$\{|\pi_i\rangle\}_{i=1}^{3}$, with excitation energy
$\Delta E_1\equiv E_1-E_\Omega$ above the ground state $|\Omega\rangle$.
With open boundaries, the triplets form a tower $|\pi_n\rangle$,
$n=1,2,\ldots$, with momenta $p_n\simeq n\pi/L$.

In the energy-ordered search, the levels found below $2m_\pi$ are
pion states belonging to this momentum tower. To target isosinglets
without first resolving the intervening pion levels, we instead
minimize $H'=H+\lambda\mathbf{J}^2$ with $\lambda=2$. This raises
every state with $J\ge1$ by at least $2\lambda$, while leaving the
$J=0$ states and their energies unchanged. We initialize the search
with $(O_S-\langle O_S\rangle)|\Omega\rangle$, where $O_S$ is the
scalar density defined in Sec.~\ref{sec:symm_lat}, and use an
orthogonality penalty of 5 to
exclude the vacuum
(Sec.~\ref{sec:params}). These calculations are performed at $D=400$
on ten ensembles (Sec.~\ref{sec:res_sigma}).

We compute and store up to 18 excited states on each of the ensembles, spanning
$ag=0.375$--$1$. We use these states to study the momentum dependence
(Sec.~\ref{sec:symm_lat}, Fig.~\ref{fig:dispersion}), measure the spatial
profiles of both current components (Figs.~\ref{fig:jznull},
\ref{fig:profile}, and~\ref{fig:duals}), and estimate the extraction
uncertainties (Sec.~\ref{sec:extraction_syst}).

\subsection{Dispersion relation}
\label{sec:dispersion relation}
\begin{figure*}[t]
\centering
\includegraphics[width=\textwidth]{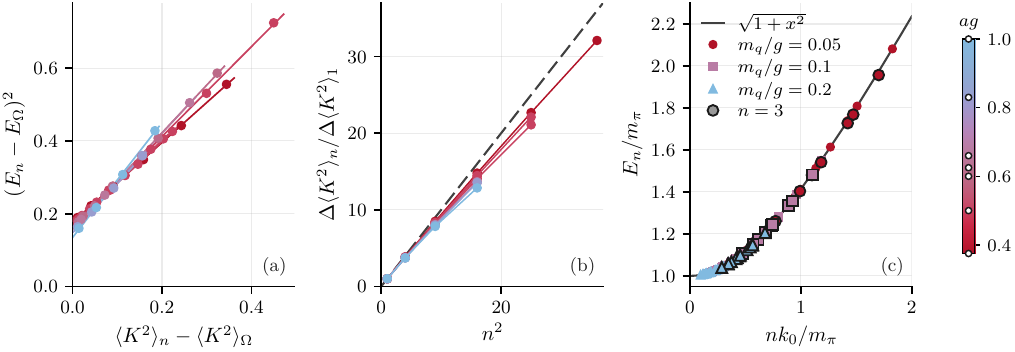}
\caption{\textbf{The pion dispersion relation.} (a) The squared excitation energy of
each triplet against its vacuum-subtracted $\langle K^2\rangle$,
Eq.~\eqref{eq:kop}, for every  ensemble with two or more triplets
($m_q/g = 0.1$), with a linear fit per ensemble, colored by the lattice
spacing (color bar, for panels (a) and (b)). (b) The same
vacuum-subtracted $\langle K^2\rangle$, normalized to the lowest triplet,
compared with $n^2$ (dashed).
(c) Every pion level of the main ensembles at the analysis masses, with
$m_\pi$ and $k_0$ of Eq.~\eqref{eq:tower} determined from the two lowest
triplets. The third triplet (dark edge), where present, is not used in
the fit. The curve is $\sqrt{1+x^2}$.}
\label{fig:dispersion}
\end{figure*}

We probe the momentum dependence of the states using the lattice
momentum operator
\begin{equation}
  K = \frac{i}{4a} \sum_f \sum_{n=1}^{N-2}
      \left( c^\dagger_{n,f}\, c_{n+2,f} - \mathrm{h.c.} \right) \, .
  \label{eq:kop}
\end{equation}
We evaluate $\langle K^2\rangle$ in the vacuum and in every triplet of
ensembles for $m_q/g=0.1$ in Sec.~\ref{sec:params}. Defining
$\Delta\langle K^2\rangle_n =
\langle K^2\rangle_n-\langle K^2\rangle_\Omega$, where $\Omega$ refers to the vacuum state, we find that
$(E_n-E_\Omega)^2$ depends linearly on
$\Delta\langle K^2\rangle_n$ in every ensemble, while the ratios
$\Delta\langle K^2\rangle_n/\Delta\langle K^2\rangle_1$ approximately
follow $n^2$ [Fig.~\ref{fig:dispersion}(a,b)]. These observations support
a relativistic dispersion relation and a tower of triplets with
approximately equally-spaced momenta, $p_n=nk_0$, where $k_0$ is the
momentum spacing.

The slope of the squared excitation energy against
$\Delta\langle K^2\rangle$ ranges from $1.10$ to $1.58$, rather than
unity. The ratios also fall increasingly below $n^2$ at higher
momenta, consistent with discretization effects. We therefore use $\langle K^2\rangle$ to
establish the form of the dispersion relation, but determine the
momentum scale from the fit
\begin{equation}
  (E_n-E_\Omega)^2 = m_\pi^2 + (n k_0)^2 ,
  \label{eq:tower}
\end{equation}
with both $m_\pi$ and $k_0$ free. This avoids fixing either the
normalization of $K$ or the effective box length when extracting
$m_\pi$. Fitting the same levels against
$\Delta\langle K^2\rangle$ instead gives masses up to $2.1\%$ lower.

We test Eq.~\eqref{eq:tower} on the ensembles by fitting
$m_\pi$
and $k_0$ to the first two triplets and predicting the third. At the
analysis masses, the predicted third-triplet excitation energy agrees
with the measured value to within $0.9\%$ in every ensemble where
three triplets are available. All pion levels in these ensembles
are consistent with the relativistic dispersion relation
[Fig.~\ref{fig:dispersion}(c)], supporting their interpretation as a
momentum tower. We label the pion states on our even-$N$ ensembles by
$\mathbf{J}^2$, $J_z$, and the tower index $n$
(Table~\ref{tab:symm}).

\begin{table}[t]
\caption{\textbf{Lattice parameters considered in the numerical results:} lattice spacing, $\beta=1/(ga)^2$, quark masses,
lattice sizes, and bond dimensions. The ensembles marked by $^\dagger$ in the last column
include additional states from calculations at $D=5000$. The
$ag=0.625$ and $0.83$ ensembles are available only at $D=5000$. }
\label{tab:grid}
\begin{ruledtabular}
\begin{tabular}{ccccc}
$ag$ & $\beta$ & $m_q/g$ & $N$ & $D$ \\
\hline
0.4 & 6.25 & 0, 0.05, 0.1, 0.2 & 30, 40, 50, 60 & 200--1000 \\
0.5 & 4.00 & 0, 0.05, 0.1, 0.2, 0.4 & 30, 40, 50, 60 & 200--1000$^\dagger$ \\
0.61 & 2.69 & 0, 0.05, 0.1, 0.2, 0.4 & 30, 40, 50, 60 & 150--800$^\dagger$ \\
0.625 & 2.56 & 0.1 & 40 & 5000 \\
0.66 & 2.30 & 0, 0.05, 0.1, 0.2, 0.4 & 30, 40, 50, 60 & 200--600 \\
0.8 & 1.56 & 0, 0.05, 0.1, 0.2, 0.4 & 30, 40, 50, 60 & 100--600 \\
0.83 & 1.45 & 0.1 & 30 & 5000 \\
\end{tabular}
\end{ruledtabular}
\end{table}

\begin{table}[t]
\caption{\textbf{Operators used to classify the lattice eigenstates of the Hamiltonian of Eq.~\eqref{eq:ham} with
open boundaries}. For $K^2$ we use vacuum-subtracted expectation values;
$O_S$ is used through its matrix elements from the vacuum.}
\label{tab:symm}
\begin{ruledtabular}
\begin{tabular}{llll}
Operator &  Values & Use \\
\hline
$\mathbf{J}^2$, Eq.~\eqref{eq:j2} & $J(J+1)$ & triplets; $J = 0$ sector \\
$J_z$, Eq.~\eqref{eq:jz} & $0, \pm1$ on $\pi$ & triplet basis \\
$K^2$, Eq.~\eqref{eq:kop} & approximately $\propto n^2$ & momentum level $n$ \\
$O_S$ & overlap & identifies $\sigma$ \\
$P$, $G$ of Ref.~\cite{Itou:2023img}  & sign & tags $\sigma$, $\eta$ \\
\end{tabular}
\end{ruledtabular}
\end{table}

\subsection{Observables}
\label{sec:observables}

\paragraph{Pion mass.}
We determine $m_\pi$ in two ways: by fitting the triplet excitation
energies to Eq.~\eqref{eq:tower} with $m_\pi$ and $k_0$ free, and from
the lowest triplet alone using
$m_\pi^2=(\Delta E_1)^2-(\pi/L)^2$ with $L=Na$. The first method does
not assume an effective box length. The two determinations agree
in the infinite-volume limit, and  we quote the dispersion fit and use
their difference as a cross-check. This approach is related to the
dispersion-relation scheme of Refs.~\cite{Itou:2023img,Itou:2024psm},
which extracts the mass from excited-state energies and momenta,
and to the fits of Ref.~\cite{Schwagerl:2025dsj}.

\paragraph{Condensate.}
We determine the condensate from the bulk average of the
ground-state staggered density,
\begin{equation}
  \Sigma_{\rm lat} = \frac{1}{a\,|\mathcal{B}|}
  \sum_{n \in \mathcal{B}} \sum_f (-1)^n \langle \Omega | c^\dagger_{n,f}
  c_{n,f} | \Omega \rangle ,
  \label{eq:sigmalat}
\end{equation}
where $\mathcal{B}$ contains the central $60\%$ of the sites.
The staggered density is the operator obtained by differentiating
the Hamiltonian with respect to $m_{\rm lat}$, as in the
Feynman--Hellmann relation. Its bulk average gives the lattice
estimator of $\Sigma=\langle\bar u u+\bar d d\rangle$ in the
normalization of Eq.~\eqref{eq:csg}. The one-flavor condensate has
been computed with tensor networks at zero and finite
temperature~\cite{Banuls:2015sta,Banuls:2016lkq}.
We describe our renormalization prescription in
Sec.~\ref{sec:res_cond}.

\paragraph{Decay constant.}
We measure the spatial component of the isovector vector current
on links through
$J^1(n)=\sum_f s_f(c^\dagger_{n,f}c_{n+1,f}+\mathrm{h.c.})$,
with $s_f=\pm1$ for the two flavors. The lattice-to-continuum
normalization factor is $1/(4a)$. For one flavor, the conserved
vector current of Eq.~\eqref{eq:ham} is
$(2a)^{-1}(c^\dagger_{n,f}c_{n+1,f}+\mathrm{h.c.})$ on a link,
consistent with the staggered correspondence
$\psi\leftrightarrow c/\sqrt{2a}$ of Ref.~\cite{Itou:2023img}.
The isospin generator $\tau^3/2$ supplies the additional factor
of $1/2$.

\begin{figure*}[t]
\centering
\includegraphics[width=\textwidth]{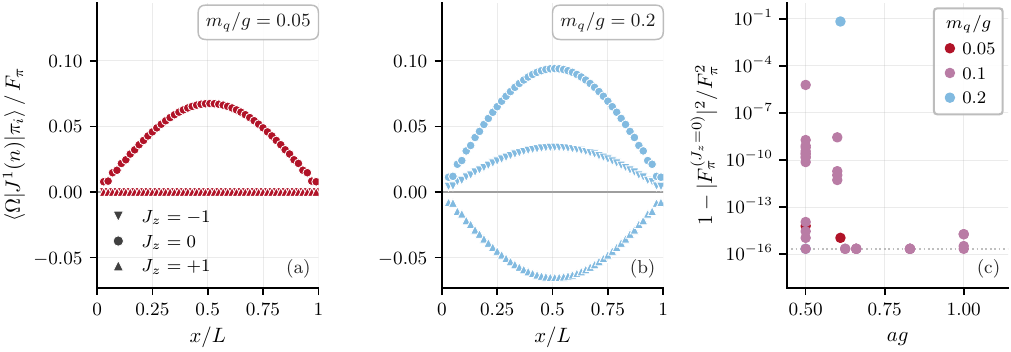}
\caption{\textbf{Null test of the current extraction.} (a,b): the $J^1$
profiles of the three triplet members at $N=50$, $ag=0.61$, normalized
to $F_\pi$ of Eq.~\eqref{eq:fpinorm} at two quark masses. The
$J_z=\pm1$ profiles vanish in an exact $J_z$ eigenbasis. At
$m_q/g=0.2$, residual mixing is observed. (c) the fraction of the invariant
missed by the nominal $J_z=0$ member alone, for every
(ensemble, level) combination at an analysis mass; points on the
dotted line are zero to double precision.
}
\label{fig:jznull}
\end{figure*}

For each triplet member, we evaluate
$y_i(x_n)=\langle\Omega|J^1(n)|\pi_i\rangle$ at
$x_n=(n+\tfrac12)a$ and fit
$y_i(x_n)=C_i\sin(\pi x_n/L)$ over the central $60\%$ of the links,
with $C_i$ the only fit parameter. Converting  to the relativistic normalization gives
(Appendix~\ref{app:norm})
\begin{equation}
  F_\pi^{(i)} = \frac{|C_i|}{4a\sqrt{\Delta E_1/L}} , \qquad
  F_\pi^2 = \sum_{i=1}^{3} \bigl|F_\pi^{(i)}\bigr|^2 .
  \label{eq:fpinorm}
\end{equation}
Summing $|F_\pi^{(i)}|^2$ over all three triplet members makes the extracted $F_\pi$ independent of the basis chosen within the triplet. In an exact $J_z$ eigenbasis, only the neutral pion ($J_z=0$) couples to the current, so the $J_z=\pm1$ profiles should vanish (Fig.~\ref{fig:jznull}). In almost all ensembles, these two profiles contribute less than $10^{-5}$ of the total squared amplitude,
where in a few ensembles they carry $6.6\%$ of the total. Summing over the full triplet retains this contribution, which would be missed by using the nominal $J_z=0$ state alone.

\begin{figure}[t]
\centering
\includegraphics[width=\columnwidth]{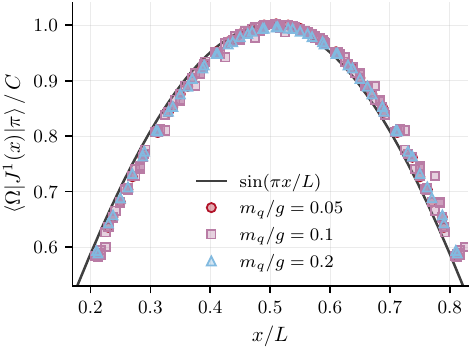}
\caption{\textbf{The one point current correlator profile.} Every ensemble at a simulated mass
is divided by its fitted amplitude $C$, against $x/L$, over the fit window,
compared with $\sin(\pi x/L)$. Ensembles with equal $N$ share the
same values of $x/L$, so points at different quark masses coincide.}
\label{fig:profile}
\end{figure}

Figure~\ref{fig:profile} shows that the profiles of all twelve
 ensembles at the analysis masses, divided by their
fitted amplitudes, collapse onto $\sin(\pi x/L)$. The residuals
have nearly the same shape on every ensemble: they are odd about
the chain center, with a root-mean-square size of
$(0.81\text{--}0.87)/N$ relative to the amplitude, independently
of $a$ and $m_q$. This is consistent with a displacement
$\delta$ of order $a$,
$\sin[\pi(x-\delta)/L]-\sin(\pi x/L)
\simeq-(\pi\delta/L)\cos(\pi x/L)$.
The links at $x_n=(n+\tfrac12)a$, $n=1,\ldots,N-1$, are centered
at $L/2+a/2$, whereas the fitted sine is centered at $L/2$.
We attempt to correct the associated $O(1/N^2)$ amplitude shift by removing  it with a volume extrapolation.

\section{Extrapolations and uncertainties}
\label{sec:analysis}
In this section we study systematic effects due to the finite
bond dimension, extrapolation choices, and the extraction procedure.
Following the strategy of~\cite{Banuls:2025wiq}, we perform each
extrapolation with several fit ans\"atze and use the midpoint of their
envelope as the central value. We assign the larger of the envelope
half-width and the parameter uncertainty of the simplest fit as the
uncertainty, which sets the weights in the next extrapolation
which we implement as uncorrelated least-squares fits, assuming estimated uncertainties to be Gaussian.
Independent contributions are combined in quadrature, and parentheses denote uncertainties in the last quoted digits.

\subsection{Sequence of limits}

\begin{figure*}[t]
\centering
\includegraphics[width=\textwidth]{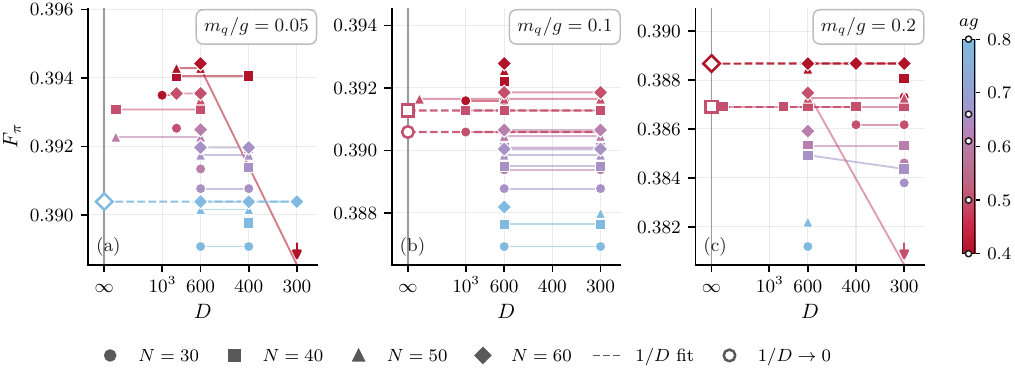}
\caption{\textbf{Bond-dimension dependence of $F_\pi$ at the three analysis
masses.} Colors indicate the lattice spacing and markers the volume.
Dashed lines show linear fits in $1/D$, open markers show their
intercepts. The vertical ranges differ between panels. Arrows mark
two accepted $D=300$ values below the plotted range, for which the
triplet subspace is not yet resolved; the next bond dimension reaches
the plateau.}
\label{fig:invd}
\end{figure*}

\paragraph{Bond dimension.}
We use the result at the largest accepted bond dimension as the
central value. When at least three accepted values are available,
we fit the largest three linearly in $1/D$ and take the difference
between the extrapolated and central values as $\epsilon_D$.
Otherwise, we use the difference between the two largest accepted
bond dimensions. Figure~\ref{fig:invd} illustrates the convergence.
For $F_\pi$, the resulting uncertainty is below $10^{-5}$ at every
analysis mass.

\begin{figure}[t]
\centering
\includegraphics[width=\columnwidth]{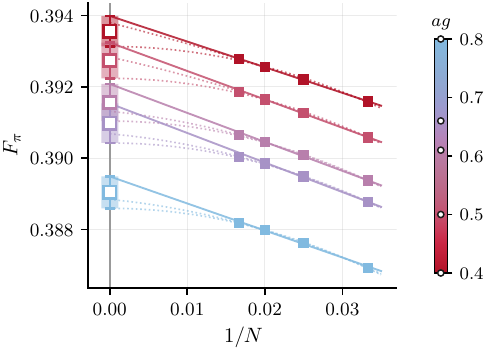}
\caption{\textbf{Volume dependence of $F_\pi$ at $m_q/g=0.1$.} Filled squares
show the finite-volume results and open squares the infinite-volume
estimates. Bands show the envelopes of the three fit ans\"atze;
the solid lines are the $\{1, 1/N\}$ fits and the dotted lines the other two ans\"atze. Colors indicate the lattice spacing.}
\label{fig:volume}
\end{figure}

\paragraph{Volume.}
At fixed $(a,m_q)$, we extrapolate the four volumes using
$\{1,1/N\}$, $\{1,1/N^2\}$, and $\{1,1/N,1/N^2\}$, where the
braces list the terms included in each fit. The $1/N^2$ term
accounts for the leading finite-volume shift to a massive excitation, while the other forms allow for
additional boundary effects~\cite{Hamer:1997dx,Banuls:2013jaa,
Schwagerl:2025dsj}. The three extrapolations differ beyond the
precision of the finite-volume results, so we retain their full
envelope (Fig.~\ref{fig:volume}). We label this systematic with $\epsilon_N$.

\begin{figure*}[t]
\centering
\includegraphics[width=\textwidth]{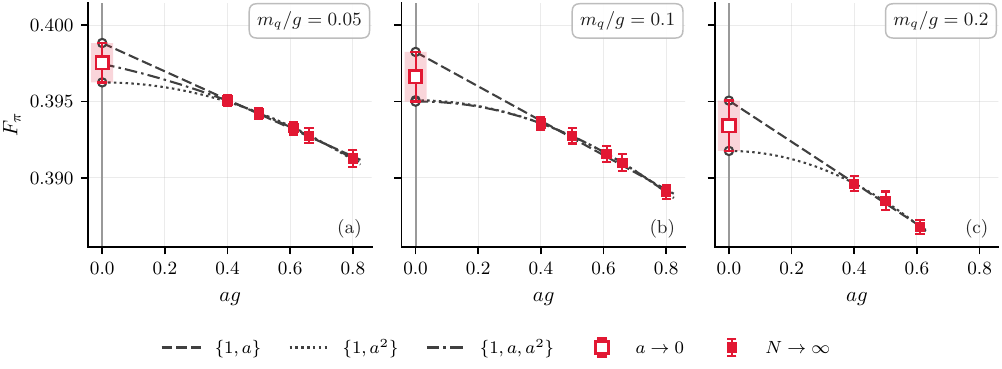}
\caption{\textbf{Continuum extrapolation of $F_\pi$ at each simulated mass.}
Filled squares show the infinite-volume results. Grey curves show
the three fit ans\"atze, with their continuum limits marked by open
circles. The shaded band shows their envelope; the open square
shows its midpoint and the assigned continuum uncertainty.}
\label{fig:continuum}
\end{figure*}

\paragraph{Continuum.}
We extrapolate the infinite-volume results using $\{1,a\}$,
$\{1,a^2\}$, and $\{1,a,a^2\}$
(Fig.~\ref{fig:continuum}), allowing for either $O(a)$ or $O(a^2)$
leading discretization effects.
For $F_\pi$,
we retain all three ans\"atze at every mass, and we denote the associated uncertainty with $\epsilon_a$.

\paragraph{Chiral limit.}
We extrapolate the continuum results at the three simulated masses
linearly in $m_q$. To test sensitivity to curvature, we also perform
a constrained quadratic fit~\cite{Lepage:2001ym}, with a prior width
for the quadratic coefficient ten times the magnitude of the fitted
linear coefficient, using $m_q/g$ as the dimensionless fit variable.
This shifts the chiral limit by $10^{-4}$ and increases its
uncertainty by $30\%$. Applying the same constrained-fit strategy
to the continuum extrapolation at $m_q/g=0.2$ gives an $a^2$
coefficient consistent with those at the two masses with five
spacings.

\subsection{Uncertainties of the extraction}
\label{sec:extraction_syst}

We estimate the extraction uncertainties by varying the fit to the profile
discussed in Sec.~\ref{sec:observables}, and by comparing the two current
components. The profile fit contributes two separate uncertainties: one from
the analytic form that is fitted, $\epsilon_{\rm p}$, and one from the window
it is fitted over, $\epsilon_{\rm w}$. For the form, both tests are centred at
$L/2+a/2$, the centre of the chain and of the fit window, to separate profile
distortions from the half-link offset. On the eleven ensembles with
$N\ge30$, the profile at the chain centre differs from the fitted peak by at
most $0.50\%$, and adding the third and fifth harmonics to the sine changes
the amplitude by at most $0.18\%$; we take the larger, $\epsilon_{\rm p} =
0.50\%$. For the window, varying the excluded boundary fraction of the fit
from $0.05$ to $0.35$ gives a standard deviation of the amplitude of at most
$0.25\%$, which we take as $\epsilon_{\rm w}$. Both are bounds on a bias of
unknown sign and are applied as relative uncertainties to every ensemble
($0.56\%$ in quadrature). Each is propagated through the extrapolations
separately, as described below, and they appear as the $\epsilon_{\rm p}$ and
$\epsilon_{\rm w}$ columns of Table~\ref{tab:budget}.

\begin{figure}[t]
\centering
\includegraphics[width=\columnwidth]{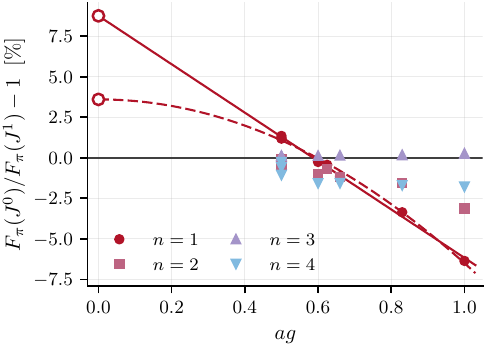}
\caption{\textbf{Relative difference between the $F_\pi$ extractions from
$J^0$ and $J^1$ at $m_q/g=0.1$.}
Markers distinguish the pion levels. Solid and dashed lines show
the $\{1,a\}$ and $\{1,a^2\}$ extrapolations of the lowest level,
open circles mark their continuum limits.}
\label{fig:duals}
\end{figure}

We also compare the determination from the spatial current $J^1$ with one
from the temporal current $J^0$, dual to the spatial axial component $A^1$
(see Sec.~\ref{sec:sumrules}). $J^0$ is defined on sites, and its profile is
fitted to a cosine with a staggered contribution. Figure~\ref{fig:duals}
shows this comparison at $m_q/g=0.1$ on eight ensembles spanning
$ag=0.5$--$1.0$, for up to the four lowest pion levels. At the lowest level
the relative difference is linear in $a$, from $+1.3\%$ at $ag=0.5$ to
$-6.4\%$ at $ag=1.0$, with little volume dependence, and its continuum
extrapolation does not vanish, although both currents must give the same
$F_\pi$ there. The effect lies in $J^0$: at this level its $a$ dependence is
four times that of $J^1$, while the $J^1$ value lies on the smooth trend of
its own level sequence. At the third level the two determinations agree
within $0.26\%$ on all seven ensembles that carry it, and their difference
extrapolates to zero within $0.2\%$. We therefore assign a relative
current-choice uncertainty $\epsilon_J = 0.26\%$, measured at $m_q/g = 0.1$
and applied at every analysis mass.

\begin{figure*}[t]
\centering
\includegraphics[width=0.94\textwidth]{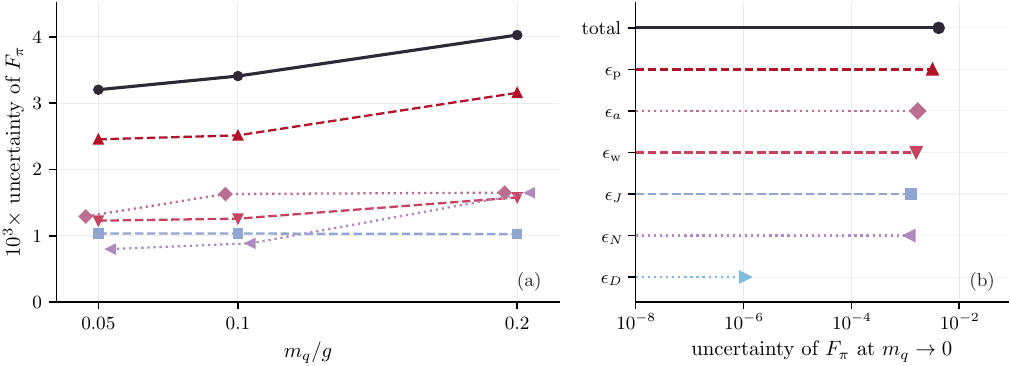}
\caption{Contributions to the uncertainty of $F_\pi$, in the notation of
Table~\ref{tab:budget}: (a) at the continuum for each mass, in units of
$10^{-3}$, with $\epsilon_D < 10^{-5}$ omitted and $\epsilon_a$, $\epsilon_N$
offset horizontally for clarity; (b) in the chiral limit, sorted by size,
where $\epsilon_a$ is the chiral-fit uncertainty $\epsilon_{m_q}$. Each row of
(b) has the color, marker and line style of the corresponding curve in (a), so
(b) also serves as the key to (a).}
\label{fig:budget}
\end{figure*}

These extraction uncertainties are propagated by shifting the input
values and repeating the extrapolations, rather than including them
in the fit weights. For fixed fits, the extrapolated observable is
a linear combination, $\mathcal{O}=\sum_i\lambda_i\mathcal{O}_i$.
A fully correlated shift $s_i$ therefore contributes
$|\sum_i\lambda_i s_i|$, whereas independent shifts contribute
$(\sum_i\lambda_i^2s_i^2)^{1/2}$. Since the correlations between
masses are unknown, we evaluate both prescriptions and retain the
larger uncertainty. The resulting budget is shown in
Table~\ref{tab:budget} and Fig.~\ref{fig:budget}. The profile
uncertainty dominates at every mass, while the bond-dimension
uncertainty is negligible.

\begin{table*}[t]
\caption{\textbf{Contributions to the uncertainty of $F_\pi/g$ from the current
matrix element, in units of $10^{-3}$, in two groups.} The limits in bond
dimension $\epsilon_D$, volume $\epsilon_N$ and lattice spacing $\epsilon_a$
are specific to each mass, and $\epsilon_D$ and $\epsilon_N$ are already
contained in $\epsilon_a$. The extraction uncertainties of
Sec.~\ref{sec:extraction_syst}, profile $\epsilon_{\rm p}$, window
$\epsilon_{\rm w}$ and choice of current $\epsilon_J$, are shared by all
ensembles. The total is the quadrature sum of $\epsilon_a$, $\epsilon_{\rm p}$,
$\epsilon_{\rm w}$ and $\epsilon_J$. In the chiral limit (last row) the limits
give the chiral-fit uncertainty $\epsilon_{m_q}$ and the extraction
uncertainties the shared uncertainty $\epsilon_{\rm sh}$.}
\label{tab:budget}
\begin{ruledtabular}
\begin{tabular}{ccccccccc}
 & & \multicolumn{3}{c}{limits} & \multicolumn{3}{c}{extraction} & \\
\cmidrule(lr){3-5} \cmidrule(lr){6-8}
$m_q/g$ & $F_\pi/g$ & $\epsilon_D$ & $\epsilon_N$ & $\epsilon_a$
& $\epsilon_{\rm p}$ & $\epsilon_{\rm w}$ & $\epsilon_J$ & total \\
\hline
0.05 & 0.397542 & $<\!0.01$ & 0.80 & 1.29 & 2.45 & 1.23 & 1.03 & 3.20 \\
0.10 & 0.396618 & $<\!0.01$ & 0.88 & 1.63 & 2.51 & 1.26 & 1.03 & 3.41 \\
0.20 & 0.393405 & $<\!0.01$ & 1.65 & 1.65 & 3.16 & 1.58 & 1.02 & 4.03 \\
\hline
$0$ & 0.399066 & \multicolumn{3}{c}{$\epsilon_{m_q} = 1.70$}
& \multicolumn{3}{c}{$\epsilon_{\rm sh} = 3.78$} & 4.15 \\
\end{tabular}
\end{ruledtabular}
\end{table*}

\section{Results}
\label{sec:results}
In this section we discuss  details on the continuum and chiral limits, and we present  our final results.

\begin{table*}[t]
\caption{\textbf{Continuum limits at each quark mass:} the pion mass from the
dispersion fit and from the lowest triplet, the amplitude $A = m_\pi/m_q^{2/3}$
(dispersion fit),
$F_\pi$ from the current matrix element, the renormalized condensate at
$\kappa = g$, and the GMOR ratio at $\kappa = g$ with the pion mass of the
dispersion fit.
The last is scheme dependent at finite $m_q$. At $m_q/g = 0.4$ only
ground-state quantities and the single-triplet pion mass are available.}
\label{tab:cont}
\begin{ruledtabular}
\begin{tabular}{ccccccc}
$m_q/g$ & $m_\pi^{\rm disp}/g$ & $m_\pi^{\rm triplet}/g$ & $A$ & $F_\pi$ &
$\Sigma_R/g$ & $F_{\rm GMOR}$ \\
\hline
0.05 & 0.2694(68) & 0.2728(72) & 1.985(50) & 0.3975(32) & $-0.2929(80)$ & 0.449(13) \\
0.10 & 0.4379(125) & 0.4395(109) & 2.033(58) & 0.3966(34) & $-0.3833(99)$ & 0.447(14) \\
0.20 & 0.7224(52) & 0.7091(165) & 2.112(15) & 0.3934(40) & $-0.5057(117)$ & 0.440(6) \\
0.40 & -- & 1.1660(289) & -- & -- & $-0.6832(62)$ & -- \\
\end{tabular}
\end{ruledtabular}
\end{table*}

\subsection{Pion mass}
\label{sec:res_mpi}

\begin{figure}[t]
\centering
\includegraphics[width=\columnwidth]{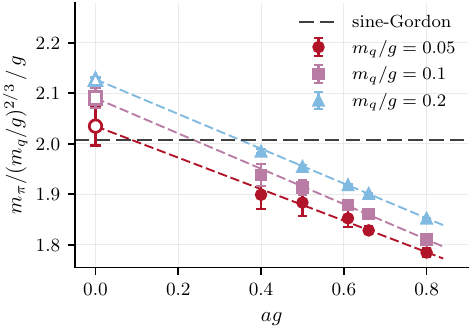}
\caption{\textbf{Pion mass amplitude $m_\pi/m_q^{2/3}$
for three quark masses.} Lines show linear fits, with their
continuum intercepts marked by open symbols. The dashed line is
the sine-Gordon value from Eq.~\eqref{eq:asg}. Error bars are the uncertainties of the infinite-volume extrapolation; the
largest, at $ag = 0.4$ and $m_q/g = 0.05$, comes from the smallest volumes
in physical units ($Lg = 12$--$24$, $m_\pi L = 3.3$--$6.4$).}
\label{fig:disc}
\end{figure}

Figure~\ref{fig:disc} shows the pion-mass amplitude $A$ defined in Eq.~(\ref{eq:asg})
as a function of the lattice spacing. The dependence is approximately
linear, with very similar slopes at the three masses. This behavior
favors a multiplicative discretization effect over a residual error
in the additive mass shift. Indeed, we can attempt a fit where we let  the additive mass renormalisation in Eq.~(\ref{eq:shift})  float with a factor $1+\epsilon$ rather than one.
Since
$\partial\ln m_\pi/\partial m_q \simeq (2/3)/m_q$, the resulting
relative shift in $m_\pi$ would scale as $1/m_q$. To distinguish
these effects, we fit the infinite-volume values to
\begin{equation}\label{eq:lnMpi}
  \ln m_\pi(a, m_q) = \mu_{m_q} + s(m_q)\,\epsilon\,\frac{a}{4}
  + g_1 a + g_2 a^2 ,
\end{equation}
with one intercept $\mu_{m_q}$ per mass and the measured logarithmic
slopes $s(m_q)=\partial\ln m_\pi/\partial m_q$.
The fit gives $\epsilon=-0.0006(95)$, consistent with the mass-shift
coefficient in Eq.~\eqref{eq:shift} at approximately $1\%$ precision
over $ag=0.4$--$0.8$. We also obtain $g_1=-0.109(30)$, resolving
a multiplicative $O(a)$ effect at $3.6\sigma$.

Using a linear continuum extrapolation at each mass, followed by a
linear extrapolation in $m_q^{2/3}$, we obtain $A=2.005(41)$, fully compatible
with the sine-Gordon value $2.008$. Applying the envelope
prescription of Sec.~\ref{sec:analysis} at each mass instead gives
$A=1.94(7)$, also consistent with the prediction.

\subsection{The isosinglet sector}
\label{sec:res_sigma}

On ten ensembles (Table~\ref{tab:sigma}) we computed the lowest
isosinglet states with the projection of Sec.~\ref{sec:states}, between
two and seven states per ensemble. At $m_q/g = 0.05$ the lowest of them is
the $\sigma$ on every ensemble: it has $\langle\mathbf{J}^2\rangle = 0$,
the largest overlap with the scalar density, and $P = G = +1$. At $N = 50$
and $ag = 0.4$, for example, $|\langle\Omega|O_S|\sigma\rangle| = 1.75$
with $P = +0.99$ and $G = +0.99$. With the momentum $k_0 = 0.155\,g$ and
the pion mass $m_\pi = 0.2661\,g$ from the dispersion fit on the same
ensemble, $m_\sigma = (E_\sigma^2 - k_0^2)^{1/2} = 0.5119\,g$ and
\begin{equation}
  m_\sigma / m_\pi = 1.924 ,
  \label{eq:sigmares}
\end{equation}
$11\%$ above the prediction $\sqrt{3}$ of
Eq.~\eqref{eq:msigma eq sqrt3 Mpi}. The $\eta$, with $P = G = -1$ and a
small scalar overlap, lies above the second level of the $\sigma$ and the
lowest two-pion states. In the remainder of this section we trace the
excess in Eq.~\eqref{eq:sigmares} to the finite volume, and show that the
$\eta$ mass is instead controlled by the lattice spacing.

\begin{table}[t]
\caption{\textbf{Isosinglet ensembles.} For each ensemble we list the box
size, $m_\pi L$ from the pion dispersion fit on the same ensemble, the
number of isosinglet states computed, and the $\sigma$ and $\eta$ masses
obtained with the pion momentum $k_0$. The $N=26$ ensemble is not part of
Table~\ref{tab:grid}; its pion dispersion fit comes from a separate
calculation at $D=200$. No $\sigma$ mass is quoted at $m_q/g=0.2$ (see
text).}
\label{tab:sigma}
\begin{ruledtabular}
\begin{tabular}{cccccccc}
$N$ & $ag$ & $m_q/g$ & $Lg$ & $m_\pi L$ & states & $m_\sigma/m_\pi$ & $m_\eta/g$ \\
\hline
50 & 0.4 & 0.05 & 20 & 5.4 & 6 & 1.924 & 0.824 \\
40 & 0.5 & 0.05 & 20 & 5.4 & 7 & 1.933 & 0.812 \\
30 & 0.66 & 0.05 & 19.8 & 5.3 & 7 & 1.953 & 0.787 \\
26 & 0.8 & 0.05 & 20.8 & 5.5 & 7 & 1.945 & 0.760 \\
30 & 0.8 & 0.05 & 24 & 6.3 & 3 & 1.892 & -- \\
40 & 0.8 & 0.05 & 32 & 8.2 & 3 & 1.824 & -- \\
50 & 0.8 & 0.05 & 40 & 10.2 & 2 & 1.796 & -- \\
60 & 0.8 & 0.05 & 48 & 12.2 & 2 & 1.783 & -- \\
40 & 0.5 & 0.1 & 20 & 8.5 & 5 & 1.788 & 0.871 \\
40 & 0.5 & 0.2 & 20 & 13.9 & 4 & -- & 1.010 \\
\end{tabular}
\end{ruledtabular}
\end{table}

Converting a finite-volume energy into a mass requires the momentum of the
state. Using $k_0$ from the pion dispersion fit, $m=(E^2-k_0^2)^{1/2}$,
assumes that the lowest isosinglet level carries the same momentum as the
lowest pion level. We test this assumption by fitting the two lowest
levels of each state to Eq.~\eqref{eq:tower}. For the $\eta$ it holds:
$k_\eta/k_0=0.995$--$1.005$, and the masses obtained with $k_\eta$ and
$k_0$ agree within $0.02\%$. For the $\sigma$ it does not: the two-level
fit gives $k_\sigma/k_0=1.28$--$1.35$ on every ensemble. For the $\sigma$
we therefore retain three prescriptions, $k_0$, the box momentum $\pi/L$,
and the momentum obtained from its own two levels, and include their
spread in the uncertainty.

\begin{figure*}[t]
\centering
\includegraphics[width=\textwidth]{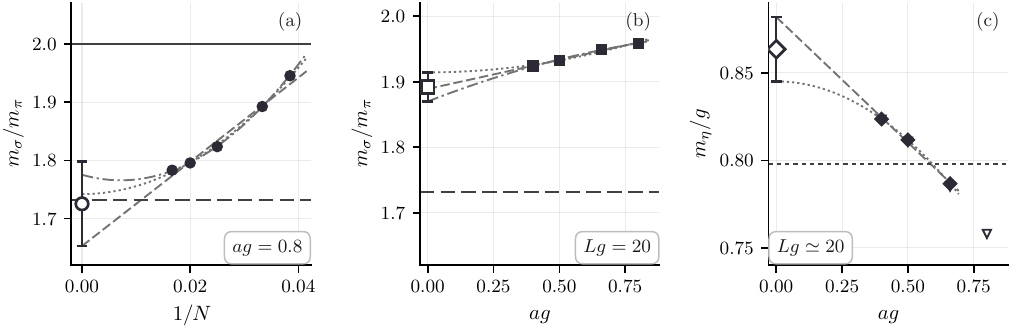}
\caption{\textbf{The isosinglet sector at $m_q/g = 0.05$.} (a)
$m_\sigma/m_\pi$ against $1/N$ at $ag = 0.8$. The light grey lines are the
three volume ans\"atze, $\{1,1/N\}$ (dashed), $\{1,1/N^2\}$ (dotted), and
$\{1,1/N,1/N^2\}$ (dash-dotted), and the open circle is the midpoint of
their envelope at $1/N = 0$; the horizontal dashed line is $\sqrt{3}$ and
the solid line the two-pion threshold. (b) The same ratio against the
lattice spacing at fixed $Lg \simeq 20$. The lines are the continuum ans\"atze $\{1,a\}$
(dashed), $\{1,a^2\}$ (dotted), and $\{1,a,a^2\}$ (dash-dotted), and the
open square is the limit of their envelope at this volume. (c) $m_\eta$ at
fixed $Lg \simeq 20$ from the two lowest levels of the $\eta$ (filled
diamonds), with the fits $\{1,a\}$ (dashed) and $\{1,a^2\}$ (dotted) and
their continuum limit (open diamond), and from the box momentum $\pi/L$
(open triangle), which is available also at $ag = 0.8$. The horizontal
dotted line is $\mu = \sqrt{2/\pi}\,g$, the $\eta$ mass at $m_q = 0$.}
\label{fig:sigma_eta}
\end{figure*}

Figure~\ref{fig:sigma_eta}(a) shows $m_\sigma/m_\pi$ at $ag=0.8$ for
$N=26$--$60$, corresponding to $m_\pi L=5.5$--$12.2$. The ratio decreases
monotonically with the volume, from $1.945$ to $1.783$, toward $\sqrt{3}$.
The envelope over the three volume ans\"atze of Sec.~\ref{sec:analysis}
and the three momentum prescriptions gives
\begin{equation}
  m_\sigma / m_\pi = 1.725(72) \qquad (N \to \infty,\ ag = 0.8) ,
  \label{eq:sigmavol}
\end{equation}
in agreement with $\sqrt{3} \simeq 1.732$, and $m_\sigma=0.418(21)\,g$. A
light-cone calculation at strong coupling found
$m_\sigma/m_\pi=1.762$~\cite{Harada:1993va}. The uncertainty is dominated
by the choice of volume ansatz: $\{1,1/N\}$, $\{1,1/N^2\}$, and
$\{1,1/N,1/N^2\}$ extrapolate to $1.653$, $1.742$, and $1.775$,
respectively, whereas the momentum prescription moves the limit only
between $1.714$ and $1.742$. The finite-volume correction to the energy of
a bound state is expected to fall off exponentially with $L$, at a rate set
by the binding momentum~\cite{Luscher:1985dn,Koenig:2011xdn}. The
polynomial ans\"atze only approximate this behavior over the five
available volumes, which is why we take the spread between them as the
uncertainty.

The dependence of the ratio on the lattice spacing is much weaker
(Fig.~\ref{fig:sigma_eta}(b)). On the four ensembles with $ag=0.4$--$0.8$
and $Lg=19.8$--$20.8$, the ratio rises with the
spacing from $1.924$ to $1.945$. It thus varies by $2\%$ over a factor of
two in the spacing, compared with $9\%$ over the volumes of panel (a). The
continuum ans\"atze $\{1,a\}$, $\{1,a^2\}$, and $\{1,a,a^2\}$ extrapolate
to $1.889$, $1.914$, and $1.870$, and their envelope gives
\begin{equation}
  m_\sigma / m_\pi = 1.892(22) \qquad (a \to 0,\ Lg = 20) .
  \label{eq:sigmacont}
\end{equation}
The continuum limit at this
volume remains $9\%$ above $\sqrt{3}$. The excess in
Eq.~\eqref{eq:sigmares} is therefore not a discretization effect; the
volume series of panel (a), where the spacing is held fixed, identifies it
as a finite-volume effect. Our result for the $\sigma$ is the
infinite-volume value of Eq.~\eqref{eq:sigmavol},  obtained at
$ag=0.8$.

Two further observations support the attribution to the finite volume. At
$m_\pi L \simeq 5.4$ the $\sigma$ lies only $0.08\,m_\pi$ below the
two-pion threshold, compared with $0.27\,m_\pi$ in the infinite-volume
limit of Eq.~\eqref{eq:sigmavol} and $0.27\,m_\pi$ in the sine-Gordon
spectrum. And at $m_q/g=0.1$, on the $N=40$, $ag=0.5$ ensemble with
$m_\pi L=8.5$, the ratio is $1.788$, already closer to $\sqrt{3}$ and
comparable to the $1.824$ found at $m_\pi L=8.2$ in the volume series. At
$m_q/g=0.2$ the $\eta$ is the lightest isosinglet, with
$m_\eta=1.010\,g$. The state with the largest scalar overlap on that
ensemble has $P=+0.94$ but $G=+0.59$; since its $G$-parity is not
established, we do not quote a $\sigma$ mass at this quark mass.

The $\eta$ (Fig.~\ref{fig:sigma_eta}(c)) behaves differently. It is heavy,
$m_\eta \simeq 0.8\,g \simeq 3\,m_\pi$ at $m_q/g=0.05$, and
$G$-odd~\cite{Itou:2024psm}, so it cannot decay into pions, which are
$G$-even. The finite-volume corrections to the mass of such a state are
exponentially small~\cite{Luscher:1985dn}, and we treat the series at
fixed $Lg \simeq 20$ as a continuum extrapolation. Its dependence on the
spacing is strong. From its two lowest levels, $m_\eta$ rises from
$0.787\,g$ at $ag=0.66$ to $0.824\,g$ at $ag=0.4$, and the envelope over
$\{1,a\}$ and $\{1,a^2\}$ on the three spacings where both levels are
resolved gives
\begin{equation}
  m_\eta = 0.864(18)\,g \qquad (a \to 0,\ m_q/g = 0.05) ,
  \label{eq:etares}
\end{equation}
$10\%$ above the value on the coarsest of them. Using instead $k_0$ or
$\pi/L$, which require only the lowest level and are therefore available
also at $ag=0.8$, gives $0.867(22)\,g$ and $0.868(23)\,g$ from four
spacings.

At $m_q=0$ the $\eta$ mass is known exactly,
$m_\eta=\mu=\sqrt{2/\pi}\,g\simeq 0.798\,g$~\cite{Schwinger:1962tp,Coleman:1976uz}.
Our value at $m_q/g=0.05$ lies $8\%$ above it, as expected for a mass that
grows with $m_q$: on the $N=40$, $ag=0.5$ ensembles, $m_\eta/g=0.812$,
$0.871$, and $1.010$ at $m_q/g=0.05$, $0.1$, and $0.2$. A linear
extrapolation of these three values in $m_q$, shifted by the continuum
correction measured at $m_q/g=0.05$, gives $m_\eta\approx 0.79\,g$ at
$m_q=0$, within $1\%$ of $\mu$. We regard this as a consistency check
rather than a determination, since three masses at one spacing do not fix
the form of the $m_q$ dependence.

The two states illustrate, in opposite ways, the two limits that a
determination on a single ensemble omits. For the $\sigma$ the volume
dominates: at $ag=0.8$ the ratio at $m_\pi L=5.5$ lies $13\%$ above its
infinite-volume limit, whereas the continuum limit at fixed volume lowers
the ratio by a small amount. For the $\eta$ the volume dependence is
expected to be exponentially small, and the spacing shifts the mass by
$10\%$ between the coarsest ensemble and the continuum. Which limit
dominates thus depends on the state: a weakly bound state is sensitive to
the volume, a heavy stable one to the lattice spacing. In summary, once
the dominant limit is taken, both isosinglet masses agree with the
low-energy theory: $m_\sigma/m_\pi=1.725(72)$ in infinite volume is
consistent with the sine-Gordon value $\sqrt{3}$, and
$m_\eta=0.864(18)\,g$ in the continuum lies above $\mu$ and extrapolates
to it within $1\%$ at $m_q=0$. Neither agreement is visible on a single
ensemble, where both masses are off by about $10\%$, so a comparison with
the low-energy theory at the few-percent level requires both limits to be
under control.

\subsection{Chiral condensate}
\label{sec:res_cond}

The lattice condensate carries the ultraviolet divergence of the free
theory~\cite{Durr:2004ta,Christian:2005yp,Banuls:2016lkq}. Following~\cite{Banuls:2016lkq}, we remove it by subtracting the
infinite-volume condensate of the free staggered fermion, and define the
renormalized condensate
\begin{equation}
  \Sigma_R = \Sigma_{\rm lat} - N_f \left[ \Sigma_{\rm free}(m_q, a)
  + \frac{m_q}{\pi} \ln \frac{4\kappa}{m_q} \right] ,
  \label{eq:sigmaR}
\end{equation}
where $\Sigma_{\rm free}$ is the condensate of a free staggered fermion at the
same mass and spacing (Appendix~\ref{app:free}; Eq.~(2.4) of
Ref.~\cite{Banuls:2016lkq}), which removes the divergence
together with the free lattice artifacts. Used alone it would also remove a
finite part that depends on $m_q$: as $a \to 0$,
$\Sigma_{\rm free} \to -(m_q/\pi)\ln[4/(m_q a)]$, a logarithm cut off in the
infrared by the fermion mass. In the interacting theory the short-distance
logarithm is cut off at the Schwinger mass, a scale independent of $m_q$, so
the free subtraction leaves a term $(N_f m_q/\pi)\ln(1/m_q)$ that belongs to
the subtraction and not to the theory. The second term in
Eq.~\eqref{eq:sigmaR} removes it: in the continuum limit
\begin{equation}
  \Sigma_R = \lim_{a \to 0} \left[ \Sigma_{\rm lat}
  + \frac{N_f m_q}{\pi} \ln \frac{1}{\kappa a} \right] ,
\end{equation}
a subtraction linear in $m_q$ at a fixed scale $\kappa$. The value of $\kappa$
is a convention and need only be independent of $m_q$: changing it to
$\kappa'$ adds $-(N_f m_q/\pi)\ln(\kappa'/\kappa)$ to $\Sigma_R$, which leaves
the coefficient of $m_q^{1/3}$ unchanged and changes $F_{\rm GMOR}$ at
relative order $m_q^{2/3}$, so that only its chiral limit is scheme
independent. We use $\kappa = g$ and vary it between $g/2$ and $2g$.

After the subtraction, the condensate extrapolates to the continuum with the
same ans\"atze as $F_\pi$ (Table~\ref{tab:cont}), including $m_q/g = 0.4$.
Fitting $\Sigma_R = -c\, m_q^{1/3} + d\, m_q$ over the four masses gives
$c = 0.751(21)$, within
$-1.2\sigma$ of the sine-Gordon value $0.7762$ of Eq.~\eqref{eq:csg}.

\subsection{Decay constant from the current matrix element}
\label{sec:res_fpi}

\begin{figure}[t]
\centering
\includegraphics[width=\columnwidth]{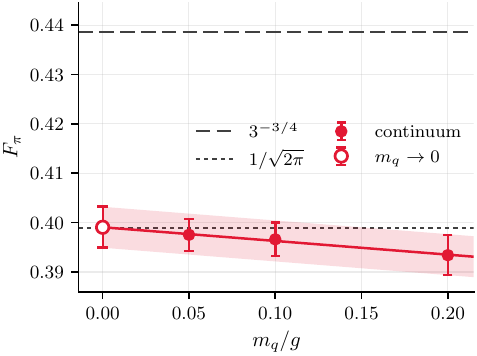}
\caption{\textbf{Continuum values of $F_\pi$ from the current matrix element.} The extrapolation to the chiral limit is shown by the open marker, with the band of the linear fit.
The dashed and dotted lines are $3^{-3/4}$ and $1/\sqrt{2\pi}$, respectively.}
\label{fig:chiral}
\end{figure}

The chiral extrapolation of the three continuum values for the decay constant as listed in
Tab.~\ref{tab:cont} is shown in
Fig.~\ref{fig:chiral} and gives
\begin{equation}
  F_\pi(m_q \to 0) = 0.3991(41) ,
  \label{eq:fpiresult}
\end{equation}
with $\epsilon_{m_q} = 1.7\times10^{-3}$ from the chiral fit and $\epsilon_{\rm sh} = 3.8\times10^{-3}$ from the
extraction uncertainties.
The result lies $+1.1\sigma$ from the
exact chiral-limit value $\sqrt{Z/2\pi} = 0.3947$ of
Eq.~\eqref{eq:fpizsg}, at the bound $1/\sqrt{2\pi}$, and $-9.6\sigma$ from
$3^{-3/4}$ result. A joint fit of all accepted infinite-volume values to a truncated double expansion
in $a$ and $m_q$, with an envelope over truncations, gives $F_\pi(m_q \to 0)=0.3992(68)$.

\subsection{The GMOR ratio and the sum rules}
\label{sec:res_gmor}

\begin{figure*}[t]
\centering
\includegraphics[width=\textwidth]{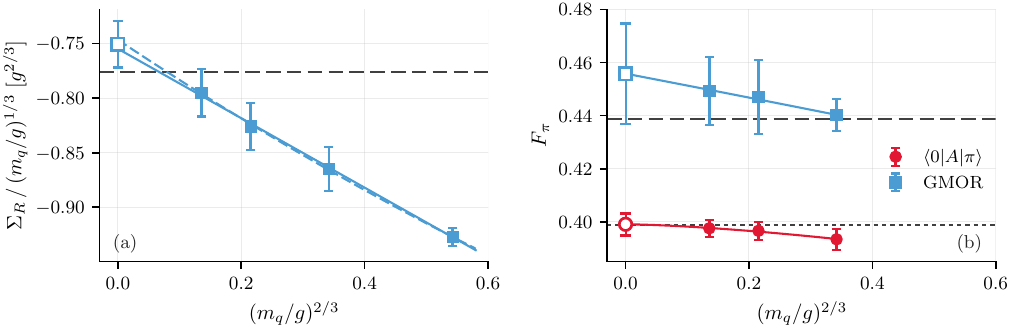}
\caption{\textbf{Chiral extrapolations of the renormalized condensate, pion decay constant, and GMOR ratio.} (a) The renormalized condensate of Eq.~\eqref{eq:sigmaR} divided by
$m_q^{1/3}$ against $m_q^{2/3}$, with the fits $-c + d\, m_q^{2/3}$ (solid)
and with an added $m_q^{4/3}$ (dashed); the open marker is $-c$ and the dashed
line the sine-Gordon value. (b) $F_\pi$ from the current matrix element (red bullets)
and the GMOR ratio at $\kappa = g$ with the pion mass of the dispersion fit
(blue squares), with their
extrapolations and intercepts (open markers); the dashed and dotted lines are
$3^{-3/4}$ and $1/\sqrt{2\pi}$.
}
\label{fig:gmor}
\end{figure*}

We extract $F_{\rm GMOR}^2(m_q) = -m_q \Sigma_R/m_\pi^2$ from the continuum values
at each mass, with both pion-mass determinations, and extrapolate in
$m_q^{2/3}$ with $\{1, m_q^{2/3}\}$, which is the form the
scheme dependence
alone requires at leading order for any $\kappa$, and with
$\{1, m_q^{2/3}, m_q^{4/3}\}$ where four masses leave a degree of freedom
(Table~\ref{tab:gmor} and Fig.~\ref{fig:gmor}). The result is
\begin{equation}
  F_{\rm GMOR}(m_q \to 0) = 0.447(20).
  \label{eq:fgmor}
\end{equation}
 Combining the fitted amplitudes of the two ingredients
instead gives $\sqrt{c}/A = 0.447(18)$.
Figure~\ref{fig:gmor} (b) shows the determination with the pion mass of the
dispersion fit of Sec.~\ref{sec:res_mpi}, while Eq.~\eqref{eq:fgmor} corresponds to the envelope
of the determinations in Table~\ref{tab:gmor}.

\begin{table}[t]
\caption{\textbf{Chiral limit of the GMOR ratio at $\kappa = g$:} the ans\"atze and pion-mass
determinations entering the envelope, with their $p$ values, and the
additional systematic uncertainties, each quoted on the envelope value.}
\label{tab:gmor}
\begin{ruledtabular}
\begin{tabular}{lcc}
$m_\pi$, ansatz & $F_{\rm GMOR}(m_q\to0)$ & $p$ \\
\hline
dispersion fit, $\{1, m_q^{2/3}\}$ & $0.4558(190)$ & 0.94 \\
lowest triplet, $\{1, m_q^{2/3}\}$ & $0.4431(141)$ & 0.99 \\
lowest triplet, $\{1, m_q^{2/3}, m_q^{4/3}\}$ & $0.4376(370)$ & 0.97 \\
\hline
envelope & $0.4467(190)$ & \\
$\kappa \in [g/2, 2g]$ & $0.4467(36)$ & \\
volume ansatz of $\Sigma$ & $0.4467(42)$ & \\
\hline
total & $0.447(20)$ & \\
\end{tabular}
\end{ruledtabular}
\end{table}

The GMOR ratio and the matrix element differ by
$F_{\rm GMOR} - F_\pi = 0.048(20)$, i.e.\ $2.4\sigma$, in agreement with the result implied by
Eq.~\eqref{eq:sr1}.

\begin{table}[t]
\caption{\textbf{Summary of the chiral limits against the analytic values.} The
current-algebra bound of Eq.~\eqref{eq:sr0}, $F_\pi/g \le 1/\sqrt{2\pi} =
0.3989$, is nearly saturated by the sine-Gordon value.}
\label{tab:summary}
\begin{ruledtabular}
\begin{tabular}{lcc}
& this work & expectation \\
\hline
$A$ & $2.005(41)$ & 2.008 (SG) \\
$c$ & $0.751(21)$ & 0.776 (SG) \\
$F_\pi$, current & $0.3991(41)$ & $\sqrt{Z/2\pi} = 0.3947$ \\
$F_{\rm GMOR}$ & $0.447(20)$ & $3^{-3/4} = 0.4387$ \\
\end{tabular}
\end{ruledtabular}
\end{table}

\section{Comparison with Monte Carlo determinations}
\label{sec:comparison}

Two Euclidean-space Lattice Monte Carlo calculations have determined $F_\pi$ in the two-flavor model,
with distinct strategies that differ from ours.
Reference~\cite{Albandea:2025dhu} simulates two flavors of Wilson fermions with
the Wilson gauge action on $64 \times 64$ lattices at $\beta = 1/(ga)^2 = 4$,
$5$ and $6$, i.e.\ $ag = 0.50$, $0.45$ and $0.41$. The configurations are
generated with a variant of hybrid Monte Carlo~\cite{Duane:1987de} that adds
winding moves between topological sectors, which otherwise freeze toward
the continuum~\cite{Albandea:2021lvl}. The renormalized mass $m_R$ is the PCAC
mass of the axial Ward identity, the pion mass and the matrix element
$G_\pi = \langle 0|P|\pi\rangle$ are obtained from the zero-momentum
correlator of the pseudoscalar density, and $F_\pi$ from that of the
temporal axial current with the density, so that $F_\pi$ is the residue of
the pion pole at each mass. The chiral extrapolations of
Ref.~\cite{Albandea:2025dhu} favor a pion decay constant of $3^{-3/4}$.

Reference~\cite{Castellanos:2023rdw} combines dynamical Wilson fermions,
generated with hybrid Monte Carlo, with quenched configurations reweighted to
dynamical overlap-hypercube fermions~\cite{Bietenholz:1999km,Bietenholz:2011ey}:
quenched configurations on $24 \times 24$ lattices, $10^4$ at $\beta = 4$ and
$3\times10^4$ at $\beta = 6$, are weighted
by the fermion determinant of the $N_f$ flavors. It determines $F_\pi$ in
three ways: from the GMOR relation with the numerical condensate and pion
mass, whose chiral extrapolation is compatible with $1/\sqrt{2\pi}$; from the
residual pion mass in small spatial volumes, the $\delta$
regime~\cite{Leutwyler:1987ak,Hip:2021jgp}, assuming
formulas of chiral perturbation theory, which gives $F_\pi = 0.3877(11)$ to
$0.3923(6)$ with Wilson fermions at $\beta = 3$ to $5$ and $0.3988(1)$ with
overlap-hypercube fermions; and from the
Witten--Veneziano relation, which gives $F_\eta = 1/\sqrt{2\pi}$, identified
with $F_\pi$.

In contrast to the Euclidean-space lattice simulation, here, the matrix element is computed between
the vacuum and the pion states themselves rather than read off the large-time
behavior of a correlator. In exchange, for the MPS based extractions shown here, the lattices are finite with open
boundaries and the states are truncated at bond dimension $D$.

\begin{figure*}[t]
\centering
\includegraphics[width=\textwidth]{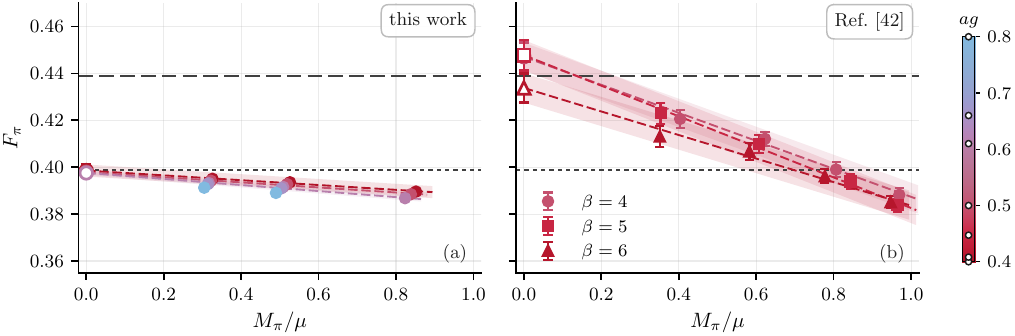}
\caption{\textbf{$F_\pi$ comparison to Monte Carlo extractions:} this work [$(a)$] and the values of Table~1 of
Ref.~\cite{Albandea:2025dhu} [$(b)$], with straight-line extrapolations and their
uncertainty bands; open markers are the intercepts. Colors give the lattice
spacing on the scale of the color bar, common to both panels ($\beta = 4$, 5,
6 is $ag = 0.50$, $0.45$, $0.41$). The dashed and dotted lines are $3^{-3/4}$
and $1/\sqrt{2\pi}$.}
\label{fig:ah}
\end{figure*}

Figure~\ref{fig:ah} compares our results with those of
Ref.~\cite{Albandea:2025dhu} against $m_\pi/\mu$, which requires no common
definition of the renormalized mass. At each lattice spacing our values extrapolate
close to $1/\sqrt{2\pi}$, while straight-line extrapolations of their Table~1
give $F_\pi=0.447(4)$, $0.448(4)$ and $0.434(5)$ at $\beta = 4$, $5$ and $6$. At the
common spacing $ag = 0.5$ and equal $m_\pi$, our values differ from theirs by
$-7.9\%$, $-5.6\%$, $-2.1\%$ at $m_q/g = 0.05$, $0.1$ and $0.2$. The two calculations agree at
the heaviest mass and separate toward the chiral limit, so the difference is in the slope of $F_\pi$ with respect to $m_\pi$ and is already present at finite lattice spacing.

The origin of this discrepancy remains unresolved. Both calculations
determine the pion-pole residue, so the difference cannot be attributed
to the distinction between $F_\pi$ and $F_{\rm GMOR}$ discussed in
Sec.~\ref{sec:sumrules}; the sum rule in Eq.~\eqref{eq:sr0} applies
to both. {Fig.~\ref{fig:ah} shows that the data of~\cite{Albandea:2025dhu} exhibit larger discretisation effects than those observed here. As noted in that work, additional data at finer lattice spacings may be needed for a reliable continuum extrapolation.}

Our result agrees with the three determinations of
Ref.~\cite{Castellanos:2023rdw}, obtained using different methods,
and with the earlier value $F_\pi=0.3945$ extracted from the
divergence of the axial current in a light-cone calculation at
strong coupling~\cite{Harada:1993va}. The latter lies within
$0.1\%$ of the exact chiral-limit value in Eq.~\eqref{eq:fpizsg}.
Reference~\cite{Castellanos:2023rdw} notes that a direct evaluation
of the current matrix element in Eq.~\eqref{eq:fpidef} ``seems to
arrive at $F_\pi=0$''. Our calculation evaluates this matrix element
directly and finds a nonzero chiral limit.

\section{Conclusions}
\label{sec:conclusions}

We have determined the pion mass, the renormalized chiral condensate,
and the pion decay constant of the two-flavor Schwinger model using
matrix product states. We quantify uncertainties from finite bond
dimension, finite volume, lattice spacing, and the chiral extrapolation,
as well as systematic effects in the extraction of the current matrix
element.

The pion mass and condensate reproduce the amplitudes of the exact
sine-Gordon description, with $A=2.005(41)$ and $c=0.751(21)$.
The mass dependence tests the additive mass renormalization of
staggered fermions at approximately $1\%$ precision and resolves
a remaining multiplicative $O(a)$ discretization effect.

Our direct determination of the vacuum-to-pion current matrix
element gives $F_\pi(m_q\to0)=0.3991(41)$, with approximately
$1\%$ precision. This is consistent with the exact sine-Gordon
value $\sqrt{Z/(2\pi)}=0.3947$ and the current-algebra bound
$1/\sqrt{2\pi}$. The GMOR ratio on the same ensembles instead
gives $F_{\rm GMOR}/g=0.447(20)$, consistent with $3^{-3/4}$. We clarify that the discrepancy between these quantities is explained by spectral relations, and follows from the fact that
states other than the pion contribute about a fifth of the GMOR
sum rule, even though the pion nearly saturates the current-algebra
sum rule.

In the isosinglet sector, the infinite-volume result
$m_\sigma/m_\pi=1.725(72)$ at $ag=0.8$ agrees with the
sine-Gordon prediction. For the $\eta$, we obtain
$m_\eta=0.864(18)\,g$ in the continuum at $m_q/g=0.05$.
These states illustrate the importance of controlling both limits:
the weakly bound $\sigma$ has substantial finite-volume effects,
while the heavier $\eta$ shows sizable discretization effects.
Results from a single ensemble can therefore differ significantly
from the extrapolated values.

Future work could improve the chiral extrapolation of $F_{\rm GMOR}$
by including lighter quark masses. A natural next step is to compute
the two-pion contributions to the isovector spectral function directly,
testing the sum-rule interpretation and extending the program to
interacting multi-hadron states, scattering, and timelike form factors.
As the complexity of these states and their real-time dynamics grows,
quantum platforms are expected to become increasingly important. Indeed, the extraction of the pion form factor and the test of dispersion relations will only be possible using a real-time approach on quantum devices or with quantum-inspired methods such as tensor networks.
The present precision benchmarks provide a foundation for validating
the state preparation and matrix-element extraction required for
such calculations.

\section*{Acknowledgments}
 We warmly thank David Albandea and Pilar Hernandez for  discussions. J.M. kindly thanks Thomas Cohen, Iv\'{a}n Burbano, Christopher Kane, and Zohreh Davoudi for thoughtful discussions relevant to this manuscript. A.J. and E.R. are supported by the Eric \& Wendy Schmidt Fund for Strategic
Innovation (grant agreement SIF-2023-004). J.B. was
supported by the U.S. Department of Energy under Contract No. DE-SC0012704.
J.M. is supported in part by the Maryland Center for Fundamental Physics
and the College of Computer, Mathematical, and Natural Sciences at the
University of Maryland, College Park; by the National Science Foundation
(NSF) through the FRHTP program under award No. PHY-2402275 and the
Graduate Research Fellowship Program under Grant No. DGE-2040435; by the
U.S. Department of Energy (DOE), Office of Science, Office of Nuclear
Physics, under contract number DE-AC02-05CH11231 and through the DOE
Topical Collaboration ``Nuclear Theory for New Physics,'' award No.
DE-SC0023663; and by the DOE Office of Science, Office of Workforce
Development for Teachers and Scientists, Office of Science Graduate Student
Research (SCGSR) program, administered by the Oak Ridge Institute for
Science and Education (ORISE) for the DOE. ORISE is managed by ORAU under
contract number DE-SC0014664. Any opinions, findings, and conclusions or
recommendations expressed in this material are those of the author(s) and
do not necessarily reflect the views of the NSF.

\appendix

\section{Normalization of the current matrix element}
\label{app:norm}

With relativistic normalization $\langle \pi(p') | \pi(p) \rangle = 2E_p L\,
\delta_{p p'}$ in a box of length $L$, the unit-norm standing wave obtained
with open boundaries is the antisymmetric combination
$|\pi_k\rangle = (|\pi(p)\rangle - |\pi(-p)\rangle)/\sqrt{4E_p L}$. With
$\langle 0 | A^0(x) | \pi(p) \rangle = E_p F_\pi e^{-ipx}$ this gives
\begin{align}
  \langle 0 | A^0(x) | \pi_k \rangle
  &= \frac{E_p F_\pi\, (e^{-ipx} - e^{ipx})}{\sqrt{4E_pL}} \nonumber \\
  &= -i F_\pi \sqrt{\frac{E_p}{L}}\, \sin(px) ,
\end{align}
so that the amplitude of the sine is $F_\pi \sqrt{E_p/L}$ up to a phase. In
two dimensions $A^0$ is the spatial component of the vector current, the
operator $J^1$ of Sec.~\ref{sec:lattice}; its lattice normalization
contributes the factor $1/(4a)$, that is $1/(2a)$ for the conserved current
of Eq.~\eqref{eq:ham} on a link, which the staggered correspondence
$\psi \leftrightarrow c/\sqrt{2a}$ of Ref.~\cite{Itou:2023img} also gives, and
$1/2$ for the generator $\tau^3/2$. With $E_p = E_1$
this gives Eq.~\eqref{eq:fpinorm}. The three factors are the state
normalization and the current normalization, both derived here, and the
measured amplitude. None is adjusted.

\section{The free staggered condensate}
\label{app:free}

For a free staggered fermion with hopping $1/(2a)$ and staggered mass $m$,
the two-site unit cell gives bands $\pm\sqrt{m^2 + \sin^2(ka)/a^2}$ on the
reduced zone $|k| \le \pi/(2a)$. The condensate is the mass derivative of the
filled lower band per unit length,
\begin{align}
  \Sigma_{\rm free}(m, a) &= -\frac{a}{2\pi} \int_{-\pi/2a}^{\pi/2a} dk\,
  \frac{m}{\sqrt{m^2 + \sin^2(ka)/a^2}} \nonumber \\
  &= -\frac{m}{\pi}\,
  \frac{K\bigl(1/\sqrt{1 + m^2a^2}\bigr)}{\sqrt{1 + m^2a^2}} ,
\end{align}
per flavor, with $K$ the complete elliptic integral of the first kind of the
stated modulus. This is Eq.~(2.4) of Ref.~\cite{Banuls:2016lkq},
there written with the parameter $k^2 = 1/(1 + m^2a^2)$ of the elliptic
integral and the opposite sign convention for $\Sigma$, and the $N \to \infty$
limit of the open-chain sum in their Eq.~(2.3). As $a \to 0$ it behaves as
$-(m/\pi)\ln[4/(ma)]$. We have
checked it against exact diagonalization of the free open chain to
$10^{-7}$.

\section{Checks of the sum-rule normalization}
\label{app:checks}

\paragraph{Pion term.}
With $\langle \pi(p) | \pi(p') \rangle = 2E_p(2\pi)
\delta(p - p')$ the one-pion states contribute $\int dp'/(4\pi E_{p'})$ to the sum
in Eq.~\eqref{eq:spectral}. With $\langle 0 | A^3_\mu | \pi(p') \rangle = i
p'_\mu F_\pi$ this gives
\begin{equation}
  F_\pi^2\, p_\mu p_\nu\, \frac{\pi\,\delta(p^0 - E_p)}{E_p}
  = 2\pi\, \theta(p^0)\, p_\mu p_\nu\, F_\pi^2\, \delta(p^2 - m_\pi^2) ,
\end{equation}
i.e.\ $\rho_\pi(s) = F_\pi^2\, \delta(s - m_\pi^2)$. Its contribution to the
second sum rule, $\int ds\, s\, \rho_\pi(s) = F_\pi^2 m_\pi^2$, then
reproduces the GMOR relation
$F_\pi^2 m_\pi^2 = -m_q \langle \bar u u + \bar d d \rangle$ in the
normalization in which $F_\pi \approx 92$~MeV in QCD~\cite{Scherer:2002tk}.

\paragraph{Free Dirac fermion of mass $m$.} The vector current creates
fermion--antifermion pairs. With the spinor completeness relation,
$\mathrm{Tr}[(\slashed{p}_2 - m)\gamma^\mu(\slashed{p}_1 + m)\gamma^\nu]$
contracted with $g_{\mu\nu}$ gives $-4m^2$ in two dimensions, and the
two-body phase space is $[s\sqrt{1 - 4m^2/s}]^{-1}$. With the transverse
structure $(p_\mu p_\nu - g_{\mu\nu}p^2)\rho(p^2)$ of a conserved current,
whose $g_{\mu\nu}$ contraction is $-s\rho(s)$,
\begin{equation}
  \rho_{\rm free}(s) = \frac{2m^2}{\pi s^2}
  \left(1 - \frac{4m^2}{s}\right)^{-1/2} \theta(s - 4m^2) .
\end{equation}
With $u = 4m^2/s$,
\begin{equation}
  \int ds\, \rho_{\rm free}(s) = \frac{1}{2\pi} \int_0^1
  \frac{du}{\sqrt{1 - u}} = \frac{1}{\pi}
\end{equation}
for every $m$, and as $m \to 0$, $\rho_{\rm free}(s) \to \pi^{-1}\delta(s)$,
the spectral function of the canonically normalized current
$\pi^{-1/2}\epsilon^{\mu\nu}\partial_\nu\varphi$. By the duality of
Sec.~\ref{sec:sumrules} the axial current has the same $\rho$. For
$\bar\psi \gamma^\mu (\tau^3/2) \psi$ with two flavors the result is
$\frac14 \cdot 2 \cdot \pi^{-1} = (2\pi)^{-1}$, the right-hand side of
Eq.~\eqref{eq:sr0}. In the massless two-flavor Schwinger model the isotriplet
$\varphi_3$ is a free massless boson, $\rho = (2\pi)^{-1}\delta(s)$, and the
sum rule is saturated, which is Eq.~\eqref{eq:fwv}.

\paragraph{The second sum rule for the free fermion.} The same spectral
function has
$\int ds\, s\, \rho_{\rm free}(s) \propto m^2 \ln(\Lambda^2/m^2)$, the
logarithmic divergence of the free condensate in
Eq.~\eqref{eq:sigmaR}; this is the divergence that Eq.~\eqref{eq:sr1}
inherits and that the subtraction of Sec.~\ref{sec:res_cond} removes.

\section{Infinite-volume values}
\label{app:tables}

Table~\ref{tab:ninf} lists the infinite-volume values of the three
observables at every spacing and mass, which are the inputs to the continuum
extrapolations.

\begin{table}[h!]
\caption{\textbf{Infinite-volume values at each spacing:} the pion mass from the
dispersion fit, $F_\pi$ from the current (where accepted), and the renormalized condensate at
$\kappa = g$. $n_N$ is the number of volumes.}
\label{tab:ninf}
\begin{ruledtabular}
\begin{tabular}{ccccc}
$ag$ & $n_N$ & $m_\pi/g$ & $F_\pi/g$ & $\Sigma_R/g$ \\
\hline
\multicolumn{5}{l}{$m_q/g = 0.05$} \\
0.4 & 4 & 0.2577(39) & 0.3951(3) & $-0.2776(68)$ \\
0.5 & 4 & 0.2556(35) & 0.3942(3) & $-0.2771(35)$ \\
0.61 & 4 & 0.2514(25) & 0.3932(4) & $-0.2709(37)$ \\
0.66 & 4 & 0.2482(11) & 0.3927(5) & $-0.2685(32)$ \\
0.8 & 4 & 0.2422(13) & 0.3913(5) & $-0.2611(19)$ \\
\multicolumn{5}{l}{$m_q/g = 0.1$} \\
0.4 & 4 & 0.4176(49) & 0.3936(4) & $-0.3676(46)$ \\
0.5 & 4 & 0.4122(31) & 0.3927(5) & $-0.3623(39)$ \\
0.61 & 4 & 0.4047(16) & 0.3916(5) & $-0.3568(18)$ \\
0.66 & 4 & 0.4010(12) & 0.3910(6) & $-0.3537(14)$ \\
0.8 & 4 & 0.3900(7) & 0.3890(4) & $-0.3449(6)$ \\
\multicolumn{5}{l}{$m_q/g = 0.2$} \\
0.4 & 4 & 0.6789(13) & 0.3896(5) & $-0.4894(18)$ \\
0.5 & 4 & 0.6685(8) & 0.3885(6) & $-0.4828(12)$ \\
0.61 & 4 & 0.6562(4) & 0.3868(5) & $-0.4753(6)$ \\
0.66 & 4 & 0.6503(3) & -- & $-0.4719(5)$ \\
0.8 & 4 & 0.6335(2) & -- & $-0.4626(2)$ \\
\multicolumn{5}{l}{$m_q/g = 0.4$} \\
0.5 & 4 & -- & -- & $-0.6477(5)$ \\
0.61 & 4 & -- & -- & $-0.6402(2)$ \\
0.66 & 4 & -- & -- & $-0.6370(1)$ \\
0.8 & 4 & -- & -- & $-0.6287(1)$ \\
\end{tabular}
\end{ruledtabular}
\end{table}

\bibliography{refs.bib}

\end{document}